\documentclass[a4paper,fleqn]{cas-dc}
\usepackage[numbers,sort&compress]{natbib}

\usepackage{graphicx}
\usepackage{subcaption}
\usepackage{multirow}
\usepackage{booktabs}
\usepackage{siunitx}

\usepackage{listings}
\usepackage{algorithm}
\usepackage{algorithmic}
\usepackage{xcolor}
\usepackage[most]{tcolorbox}
\usepackage{soul}
\definecolor{cutgreen}{RGB}{160,235,160}

\renewcommand{\hl}[1]{#1}

\soulregister\cite7
\soulregister\ref7
\soulregister\textsc7
\soulregister\texttt7
\soulregister\textit7
\usepackage{tabularx}

\definecolor{commentgreen}{RGB}{0, 128, 0}
\definecolor{keyblue}{RGB}{0, 0, 200}
\definecolor{stringorange}{RGB}{200, 100, 0}
\definecolor{lightgray}{RGB}{245, 245, 245}

\lstdefinestyle{promptstyle}{
    basicstyle=\small\ttfamily,
    breaklines=true,
    breakatwhitespace=true,
    columns=fullflexible,
    keepspaces=true,
    frame=single,
    rulecolor=\color{gray!60},
    backgroundcolor=\color{gray!5},
    framesep=6pt,
    xleftmargin=6pt,
    xrightmargin=6pt,
    aboveskip=10pt,
    belowskip=10pt,
    showstringspaces=false,
    captionpos=t,
}

\ExplSyntaxOn
\keys_define:nn { cas / fig }
  { unknown .code:n = { \tl_set:Nx \l_fig_pos_tl { \l_keys_key_str } } }
\keys_define:nn { cas / tbl }
  { unknown .code:n = { \tl_set:Nx \l_tbl_pos_tl { \l_keys_key_str } } }
\ExplSyntaxOff

\ExplSyntaxOn
\cs_set:Npn \__make_tbl_caption:nn #1#2
{
  \l_tbl_align_tl
  \skip_vertical:N \l_tbl_abovecap_skip
  {\parbox{ \dimexpr(\l_tbl_width_dim)}
    {\centering\sffamily\small\textbf{\color{scolor}#1}\par#2\par\vskip4pt }}
  \skip_vertical:N \l_tbl_belowcap_skip
}
\ExplSyntaxOff

\newdefinition{example}{Example}

\begin{document}
\let\WriteBookmarks\relax
\def\floatpagepagefraction{1}
\def\textpagefraction{.001}
% Let floats sit close to where they are cited instead of piling up at the end
\renewcommand{\topfraction}{0.9}
\renewcommand{\bottomfraction}{0.8}
\renewcommand{\textfraction}{0.07}
\renewcommand{\floatpagefraction}{0.7}
\renewcommand{\dbltopfraction}{0.9}
\renewcommand{\dblfloatpagefraction}{0.7}
\setcounter{topnumber}{3}
\setcounter{bottomnumber}{2}
\setcounter{totalnumber}{5}
\setcounter{dbltopnumber}{3}

\shorttitle{MalAgent: Explainable Fileless Malware Detection Without Labeled Training Data}
\shortauthors{N.K. Son et al.}

\title[mode=title]{MalAgent: Explainable Fileless Malware Detection Without Labeled Training Data}

%% ------------------------------------------------------------------
%% Authors -- TODO: fill in. C&S uses single-anonymized review, so
%% authors and affiliations must appear. Order must match Editorial Manager.
%% Give full postal address incl. country; corresponding author's e-mail.
%% ------------------------------------------------------------------
\author[1]{Nguyen Khanh Son}[orcid=0009-0006-2133-0692]
\cormark[1]
\ead{nkhanhson@uninsubria.it}

\author[1]{Barbara Carminati}[orcid=0000-0002-7502-4731]
\ead{barbara.carminati@uninsubria.it}

\author[1]{Elena Ferrari}[orcid=0000-0002-7312-6769]
\ead{elena.ferrari@uninsubria.it}

\affiliation[1]{organization={Department of Theoretical and Applied Sciences (DiSTA), University of Insubria},
            addressline={Via O. Rossi 9, Padiglione Rossi},
            city={Varese},
            postcode={21100},
            country={Italy}}

\cortext[1]{Corresponding author}

\begin{abstract}
Fileless malware executes in memory by leveraging legitimate binaries, making it mostly invisible to traditional signature-based detection tools. Recent work focuses on applying machine learning to detect fileless malware through system behavioral events and achieves strong performance, but at the cost of requiring a large amount of labeled training data. As fileless malware continues to evolve, collecting and labeling samples remains costly and difficult to scale. To address this challenge, we present MalAgent, an agentic framework for fileless malware detection on Windows systems that requires no labeled data for initial deployment. MalAgent employs a collaborative multi-agent architecture enhanced with Retrieval-Augmented Generation (RAG), enabling behavioral summarization of event logs, threat classification, evidence-based verdict verification, and continuous improvement through human feedback. By leveraging the MITRE ATT\&CK knowledge base, the RAG component incorporates real-world threat intelligence to support grounded and explainable detection decisions. Evaluated across three datasets, MalAgent achieves competitive performance against state-of-the-art methods in few-shot settings and demonstrates its ability to detect previously unseen fileless malware families.
%that are by its knowledge base.
\end{abstract}

%% Optional graphical abstract (min. 1328 px wide, readable at 13 cm):
%\begin{graphicalabstract}
%\includegraphics[width=\linewidth]{Figures/full_framework.pdf}
%\end{graphicalabstract}

% Highlights (optional for C&S) -- removed from this version of the PDF.
% Kept here for reference; uncomment to re-enable, or upload as a separate
% "highlights" file. 3-5 bullets, max 85 characters each (incl. spaces).
%\begin{highlights}
%\item MalAgent detects Windows fileless malware without labeled training data
%\item Four cooperating agents summarize, classify, verify, and learn from feedback
%\item Retrieval over MITRE ATT\&CK grounds verdicts in known attack techniques
%\item Analyst feedback raises F1 on DARPA OpTC H201 with 1.5\% of cases reviewed
%\item Detects unseen fileless families with over 90\% average recall
%\end{highlights}

% 5-10 keywords, separated by \sep

\maketitle

\section{Introduction}

In 2026, more than 500,000 new and distinct malware samples are identified daily\footnote{\url{https://www.sentinelone.com/cybersecurity-101/cybersecurity/malware-statistics/}}.
Beyond this increase in volume, malware continues to evolve in sophistication, with attackers adopting new, more powerful techniques to circumvent detection mechanisms. 
Among these techniques, fileless malware has emerged as an effective attack vector for compromising targeted computer systems. A recent security report revealed that 86.2\% of detections associated with critical incidents across customer environments involved fileless malware\footnote{\url{https://reliaquest.com/blog/living-off-the-land-fileless-malware/}}, establishing it as a dominant attack vector among modern threat actors. Unlike traditional malware,  fileless malware attacks execute directly in memory under legitimate system binaries, such as PowerShell or Windows Management Instrumentation~\cite{liu2024survey}. This malware does not require delivering any file to disk, leaving few or no disk artifacts and allowing it to bypass many file-based malware detection systems. 

Recent approaches to fileless malware detection generally fall into two main categories: memory-based and behavior-based. Memory-based approaches analyze runtime memory to detect malicious artifacts invisible to traditional disk scanners \cite{singh2025unveiling,botacin2020near,liu2023mrm,rai2026deep,karaa2026hap}. However, each memory dump reflects the system state at the moment it is acquired. Although multiple snapshots can be collected over time, short-lived activity occurring between acquisitions may be missed, so memory snapshots may not fully characterize an attack that unfolds as a chain of behaviors spanning multiple processes. Behavior-based approaches instead reconstruct system behavior from events logged by the operating system, analyzing these event sequences to identify suspicious behavioral patterns, including those related to fileless malware \cite{wakodikar2024graphite,amer2025graphshield,wang2020you,rahman2026fileless}. Across both categories, an increasing number of methods rely on machine learning (ML) to distinguish malicious from benign activities \cite{singh2025unveiling,liu2023mrm,wakodikar2024graphite,amer2025graphshield}. However, these ML-based approaches share two fundamental limitations. 
First, most ML-based approaches rely on supervised training on labeled datasets, while unsupervised methods remain comparatively rare in this domain. This is especially problematic for fileless malware, since the absence of on-disk artifacts makes labeled sample collection far more difficult than for traditional file-based malware. As adversaries continually develop new malware families and attack variants, these models must be retrained at considerable cost to remain effective, yet still fail to generalize beyond the distribution on which they were trained \cite{deldar2023deep}. Second, most existing approaches either provide no explanation or generate it post hoc~\cite{yan2026provagent,aly2025ocr,gandhi2025shield}, separately from the model that makes the detection decision. Recent behavior-based methods attempt to address this issue by integrating the prediction output with a large language model (LLM) as a post-hoc explanation module. For instance, ~\cite{yan2026provagent,aly2025ocr,gandhi2025shield} convert system event logs into a provenance graph, in which nodes represent system entities, such as processes, files, and network sockets, and edges represent the interactions between them, and apply a Graph Neural Network (GNN) to detect malware. In these approaches, the GNN issues a binary detection verdict, which is then passed to an LLM to generate a natural-language explanation. However, because GNNs are inherently black-box models, the LLM lacks access to the underlying behavioral evidence and the reasoning behind the prediction, so the resulting explanation is an assumption rather than an accurate reflection of the actual detection logic. Recently, a training-free approach~\cite{yang2026llm} prompts a single LLM with retrieved MITRE ATT\&CK techniques to generate the verdict and its explanation in one pass. However, such a single-pass design cannot learn from new malware families after deployment, and nothing verifies that its verdicts and explanations are consistent with the observed events.
%Graphite \cite{wakodikar2024graphite} takes a step further by monitoring system behavioral events over time and constructing system provenance graphs by extracting the relationship between system objects such as files, processes, network sockets, and the events connecting them. Graphite applies a Graph Neural Network (GNN) for detection to better capture the fileless attack chain. 
%To improve the interpretability of graph-based detection, recent approaches integrate prediction output with LLMs as a post-hoc explanation module \cite{yan2026provagent,aly2025ocr,gandhi2025shield}, using LLMs to translate graph prediction outputs into natural-language summaries. However, the detection decision itself remains anchored to the GNN, so the LLM neither observes the raw behavioral evidence nor participates in the reasoning process. Consequently, the explanations are bound by the fidelity of graph representation and inherit its generalization limitations. 
%Because GNNs are inherently black-box models, the LLMs used for post-hoc explanation have no access to the reasoning underlying the prediction, so the explanations they produce are speculative approximations rather than genuine reflections of the detection logic. This lack of transparency leaves analysts unable to understand why an alert was triggered, verify its validity, or pinpoint the core malicious activity within a process chain.

To address these limitations, in this paper, we propose MalAgent, a multi-agent framework for fileless malware detection targeting Windows systems. Rather than requiring supervised training on labeled samples before deployment, MalAgent leverages the reasoning capabilities of pretrained LLMs and Retrieval-Augmented Generation (RAG) to interpret Windows behavioral telemetry.  MalAgent uses the MITRE ATT\&CK framework as its external knowledge base, making real-world attack technique descriptions retrievable via RAG to ground detection justifications in observed threat intelligence. During operation, MalAgent can incorporate analyst-reviewed cases and refine behavioral constraints without updating the LLM parameters.

To structure the reasoning process and improve reliability, MalAgent employs a collaborative multi-agent architecture comprising four distinct agents: (1) ThreatProfiler, which generates high-level behavioral summaries based on raw Windows events; (2) ThreatClassifier, which produces detection decisions with natural language justifications informed by RAG; (3) VerdictGuard, which validates predictions against the raw Windows event log to ensure decisions are grounded in observed behaviors rather than hallucinated artifacts; (4) FeedbackIntegrator, which analyzes the failure cases (sequences that VerdictGuard cannot verify after $k$ retry rounds and therefore escalates to a security analyst for manual review) and updates the behavioral constraints of ThreatClassifier and VerdictGuard to improve the overall performance. 
Altogether, these agents decouple detection from training data availability and produce structured, human-readable explanations that allow analysts to directly identify the behaviors that triggered an alert and locate the core malicious activity within a process chain.  
%\hlg{MalAgent requires no supervised training of model parameters (e.g., no fine-tuning, no gradient updates, or task-specific training). This distinguishes MalAgent from existing approaches that must be trained on labeled or representative data before deployment.}
 
%Classification is performed at inference time using pretrained LLMs, RAG, and prompting. 

Our main contributions can be summarized as follows: 
\begin{enumerate}
\item We propose MalAgent, a multi-agent framework for Windows fileless malware detection that requires no task-specific model training.  MalAgent combines behavioral summarization, MITRE ATT\&CK-grounded classification through RAG, evidence-based verdict verification, and feedback-driven adaptation to support explainable detection and continuous improvement without updating the backbone LLM parameters. 
\item We design an explainability mechanism that produces structured, natural-language justifications for every detection decision, identifying the specific attack techniques and malicious events within a process chain.
\item We conduct a systematic empirical evaluation across three datasets, namely MITRE, Fileless Malware, and the H201 dataset \cite{splunk,optc}. The results demonstrate that MalAgent achieves competitive performance against supervised and LLM-based baselines. Through ablation studies, we investigate the contributions of the individual components, while additional experiments evaluate feedback-driven adaptation and generalization across previously unseen malware families.
\end{enumerate}

The remainder of this paper is organized as follows.
Related work is discussed in Section~\ref{related_work}. Section~\ref{background} presents background information on fileless malware, System Monitor events, the MITRE ATT\&CK framework, and agentic AI, whereas Section~\ref{method_main} describes the details of MalAgent.
Section~\ref{experiment_} provides experimental results.
Finally,  Section~\ref{conclusion} concludes the paper.
%ppendix ~\ref{appendix_} contains the full agent prompts, data preprocessing details, the backbone LLM evaluation, and detailed experimental results on unseen malware families.
The full agent prompts are provided in the supplementary material. Code and additional resources are available at \url{https://github.com/sonnk1108/MalAgent1108}.
%The remainder of the paper is structured as follows. 

\section{Related Work \label{related_work}}

  Existing work in fileless malware detection broadly falls into two categories: memory-based and behavior-based. For the memory-based approaches, memory forensic tools, such as Redline, Memoryze, Volatility, and VolMemLyzer~\cite{dehfouli2025memory}, are used to extract memory-related features, which are then analyzed for malware detection. For instance, Leng et al.  \cite{leng2023meminspect} propose MemInspect, which uses Volatility to extract 42 features, then uses them to train an Extra Tree model. By separating memory into many Virtual Address Descriptor regions, MemInspect is able to detect malicious code injected into the legitimate process and identify the specific memory region involved. Singh et al. \cite{singh2025unveiling} design a framework named Argus that first extracts key features (e.g., registry writes, process injection indicators, network activity) from the memory dump of a suspicious process using Volatility, then uses a fine-tuned Llama model to generate natural-language explanations for these extracted features. These explained features are then passed to a fine-tuned BERT model to identify the stage of the fileless malware attack lifecycle (initial, pre-operational, operational, or final) to which the sample belongs. Preston et al. \cite{preston2026detecting} combine features extracted by Volatility with recurrent neural networks to detect fileless malware. They compare four RNN architectures, including Simple RNN, LSTM, GRU, and BiLSTM, on a small dataset of 50 labeled memory snapshots, reporting strong detection performance across all models. Elongha et al. \cite{elongha2025real} present a hybrid CNN-Autoencoder approach for real-time fileless malware detection, using a CNN to classify labeled memory operation features and an autoencoder to flag zero-day anomalies via reconstruction error on unlabeled data. Trained on 335 memory dump samples, the tuned model reports 100\% accuracy with zero false positives. 
%\hlg{Although memory dumps provide rich forensic artifacts, each dump reflects the state of volatile memory at the moment it is acquired. Multiple snapshots can in principle be collected over time, but short-lived malicious activity occurring between two acquisitions may be missed, so the behavioral evolution of fileless malware across its execution lifecycle is only partially observed.} To address this, system behavioral monitoring approaches
System behavioral monitoring approaches analyze runtime Windows activity rather than memory state. Wang et al. \cite{wang2020you} demonstrate that system behavior can expose fileless malware that evades memory-based detection. Amer et al. \cite{amer2025graphshield} convert dynamic API call sequences into temporal graphs, then conduct experiments with various GNN variants, such as GCN, GAT, and GIN. The experiments show that the GNN-based models outperform traditional sequence-based deep learning models, including CNN, LSTM, and GRU. Wakodikar et al. \cite{wakodikar2024graphite} develop Graphite, to our knowledge the only published supervised method that operates directly on Windows Sysmon event logs for fileless malware detection, making it the closest baseline to MalAgent. Graphite constructs a provenance graph from Sysmon logs, where nodes represent system entities (processes, files, registry keys, network endpoints) and edges capture their interactions. It then applies taint analysis~\cite{clause2007dytan} to reduce the graph to a subgraph of suspicious data-flow paths, encodes it via N-gram features, and classifies it with a Random Forest classifier trained on labeled samples. The supervised and hybrid approaches discussed above share two limitations. First, they require labeled training data before deployment. This data must be collected and periodically refreshed as new malware families emerge, since ML-based malware detectors are known to degrade on samples that drift away from their training distribution \cite{deldar2023deep,yang2021cade}. Second, they either provide no human-interpretable explanation for their detection decisions or generate it post hoc. Unlike these approaches, Yang \& Hsu~\cite{yang2026llm} operate on Sysmon logs without requiring training. They prompt a single LLM with the most similar MITRE ATT\&CK technique retrieved through RAG to classify process trees built only from Sysmon process creation events and explain the verdict. However, the verdict is generated in a single LLM call without being verified against the raw events, and the authors report false positive rates of up to 19.6\%. Moreover, the system cannot learn from new cases after deployment, which the authors acknowledge as a limitation.
  These limitations motivated the design of MalAgent, which requires no training, verifies each verdict against the raw events through VerdictGuard, and learns from analyst-reviewed cases through FeedbackIntegrator. Table~\ref{tab:related_comparison} summarizes the differences in core components between MalAgent and the approaches discussed above.
\begin{table*}[t]
\centering
\small
\renewcommand{\arraystretch}{1.15}
\begin{tabularx}{\textwidth}{>{\raggedright\arraybackslash}X c c c c c}
\toprule
\textbf{Approach} & \textbf{Input} & \textbf{Training-free} & \textbf{Explanation} & \textbf{Verdict verification} & \textbf{Feedback-driven adaptation} \\
\midrule
MemInspect~\cite{leng2023meminspect} & Memory-based  & No & No & No & No \\
Argus~\cite{singh2025unveiling} & Memory-based & No & No & No & No \\
Preston et al.~\cite{preston2026detecting} & Memory-based & No & No & No & No \\
Elongha et al.~\cite{elongha2025real} & Memory-based & No & No & No & No \\
GraphShield~\cite{amer2025graphshield} & Behavior-based & No & No & No & No \\
Graphite~\cite{wakodikar2024graphite} & Behavior-based & No & No & No & No \\
GNN + LLM~\cite{yan2026provagent,aly2025ocr,gandhi2025shield} & Behavior-based & No & Post-hoc & No & No \\
Yang \& Hsu~\cite{yang2026llm} & Behavior-based & Yes & MITRE-based & No & No \\
\midrule
\textbf{MalAgent (ours)} & Behavior-based & Yes & MITRE-based & Yes & Yes \\
\bottomrule
\end{tabularx}
\caption[Comparison of MalAgent with related approaches.]{Comparison of MalAgent with related approaches.}
\label{tab:related_comparison}
\end{table*}

%A parallel line of work constructs system-wide provenance graphs from audit logs to detect complex multi-stage Advanced Persistent Threat, demonstrating strong results on DARPA TC and OpTC benchmarks \cite{cheng2024kairos,jiang2025orthrus,goyal2024r,bilot2025sometimes}. While these systems operate on similar telemetry sources, they target APT-level whole-system intrusion detection rather than the targeted fileless execution chain analysis. 

\section{Background \label{background}}
In this section, we provide the background to establish the foundation for MalAgent. In Section~\ref{fl}, we describe fileless malware and how it operates. In Section~\ref{sysmon}, we introduce the structure of System Monitor Event, which serves as MalAgent's primary input. Section~\ref{mitre} describes the MITRE ATT\&CK framework, which we use to justify the prediction of MalAgent. Finally, in Section~\ref{rag}, we present the background on agentic AI and
Retrieval-Augmented Generation.

\subsection{Fileless Malware \label{fl}}

Fileless malware is a class of malicious software that operates primarily in memory, avoiding disk-based executables and instead injecting code via vulnerable applications or trusted system tools \cite{liu2024survey}. It has become a popular attack type due to its stealth and difficulty of detection, and memory is the execution surface for all such payloads \cite{paul2026forensic, liu2024survey}. Table~\ref{tab:fileless_taxonomy} groups common fileless techniques by where the malicious payload resides. The most evasive ones keep the payload only in volatile memory. For example, Pikabot assembles its final payload in memory to avoid writing it to disk, while ABK injects shellcode into the legitimate \texttt{svchost.exe} process so that its activity appears to come from a trusted Windows component~\cite{mitre2026v19}. Living-off-the-Land (LotL) techniques also operate in memory, but unlike process injection, they do not inject code into other processes. Instead, the malicious logic is delivered as commands or scripts that are executed by legitimate pre-installed system utilities. For example, an attacker can abuse \texttt{mshta.exe} to fetch and execute a remote scriptlet directly in memory through a \texttt{javascript} command-line argument, without writing any payload to disk. Because these binaries are trusted by the operating system and often whitelisted, defenders cannot simply block them without disrupting normal operations, which lets attackers blend malicious actions with routine administrative tasks \cite{ongun2021living}. Other fileless malware families rely on fileless storage, hiding code in operating-system structures, such as the Windows registry, that traditional file-based scanners typically do not inspect. PipeMon, for instance, stores its encrypted payload in the registry under \texttt{HKLM\textbackslash SOFTWARE}~\cite{mitre2026v19}. 
%\hlg{Similarly, NTFS alternate data streams can conceal malicious code in additional data streams associated with a legitimate file, without changing the size of its default data stream \cite{liu2024survey}. Malicious documents sit at the edge of this class. Although the document itself is a file written to disk, it does not carry a standalone executable payload. Instead, it embeds malicious code (e.g., macros or scripts) that a trusted application, such as a word processor, executes to load later stages into memory \cite{liu2024survey}.}

% preamble: \usepackage{tabularx,multirow}
\begin{table}[htbp]
\centering
\small
\renewcommand{\arraystretch}{1.15}
\begin{tabularx}{\columnwidth}{
  >{\raggedright\arraybackslash}p{1.9cm}
  >{\raggedright\arraybackslash}p{1.9cm}
  >{\raggedright\arraybackslash}X}
\toprule
\textbf{Technique} & \textbf{Payload location} & \textbf{Characteristics} \\
\midrule
Process injection & Memory & Executing malicious code in another live process's address space.  \\
\midrule

LotL & Memory &Executing malicious code via the designed functionality of a legitimate binary. \\
\midrule
Registry-resident code & Registry hive & Stored as registry values rather than as a standalone file, which conventional file scanners typically do not inspect. \\
\midrule

ADS abuse & NTFS alternate data stream & Hidden from directory listings, and the host file's size is unchanged. \\
\midrule
Malicious document & Document file & Embedded macros or scripts are executed by a trusted application, which loads later stages into memory. \\
\bottomrule
\end{tabularx}
\caption{Common fileless techniques, where the payload resides, and their main characteristics.}
\label{tab:fileless_taxonomy}
\end{table}

\subsection{System Monitor Event \label{sysmon}}

System Monitor (Sysmon) is a Windows system service and device driver from Microsoft Sysinternals that delivers pre-filtered, structured telemetry to 
the Windows Event Log\footnote{\url{https://learn.microsoft.com/en-us/windows/security/operating-system-security/sysmon/sysmon-events}}. Sysmon captures low-level telemetry about system activity, such as process creation, registry modification, and network communication, that can be used to understand how software operates on the system over time. Each Sysmon event records what happened, when it occurred, which process was involved, and the surrounding execution context. 

\begin{figure}[!htbp]
    \centering
    \includegraphics[width=1\linewidth]{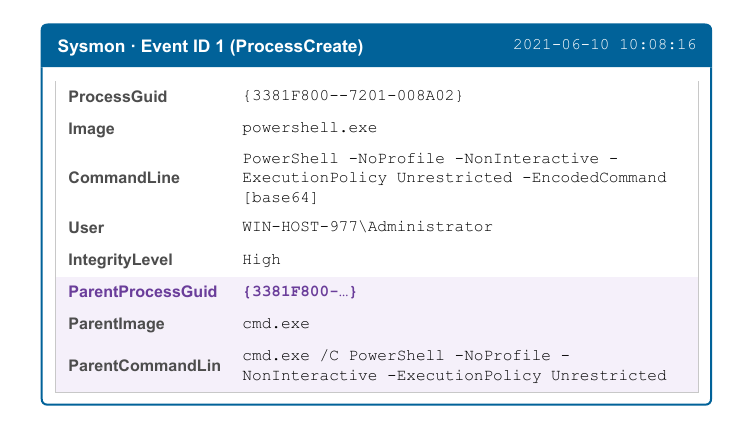}
    \caption{Process creation event log.}
    \label{sys_eexmp_1}

\end{figure}

For example, the event reported in Figure \ref{sys_eexmp_1} records what occurred (process creation), when (timestamp), which process (\textit{powershell.exe} spawned by \textit{cmd.exe}), and the execution context (launched with  \textit{-NoProfile -NonInteractive -ExecutionPolicy Unrestricted}).
Each Sysmon event carries a globally unique identifier, \texttt{ProcessGuid}, that persists across related events. Furthermore, each event also includes fields such as \texttt{ParentImage} and \texttt{ParentCommandLine} that capture parent-child process relationships. MalAgent groups events by \texttt{ProcessGuid} to reconstruct a full behavioral chain rather than analyzing isolated events. This design is well-suited for fileless malware, as LotL techniques rely on short spawn chains (e.g., \textit{winword.exe} $\rightarrow$ \textit{cmd.exe}), and such chains remain observable through the parent information embedded within each child event, without requiring explicit cross-process linking. This distinguishes our scope from approaches targeting multi-stage Advanced Persistent Threat (APT) campaigns, where attack chains span multiple process generations and would require explicit process tree reconstruction.

\subsection{MITRE ATT\&CK \label{mitre}} MITRE Adversarial Tactics, Techniques, and Common Knowledge (ATT\&CK) is a comprehensive knowledge base of adversarial behaviors observed in real-world operating environments created by the MITRE Corporation \cite{al2024mitre}. This framework is widely used in behavioral analytics \cite{pirca2023empirical,azimi2025cil,yulianto2025enhancing,rashid2025risk}. It structures threat actor behavior using the \textit{Tactics, Techniques, and Procedures} (TTP) framework, describing the methods, strategies, and actions employed by malicious actors. The \textit{Tactics} represent the goal of the threat actor, or the reason for performing an action. \textit{Techniques} describe how a threat actor achieves a given  \textit{Tactic}, specifying the class of actions performed.  Each technique is assigned a unique identifier of the form \texttt{T\textit{XXXX}} for top-level techniques (e.g., \texttt{T1055} - Process Injection) and \texttt{T\textit{XXXX.YYY}} for sub-techniques that refine a parent technique (e.g., \texttt{T1566.002} - Spearphishing via Link). \textit{Procedures} provide detailed, real-world implementations of how a specific  \textit{Technique} is executed, capturing the precise, actionable steps taken by a particular adversary or malware sample. 
%\hlg{For example, in the case of the famous ransomware WannaCry, the \textit{Tactic} is Impact (TA0040), as the threat actor aims to prevent the victim from recovering its data. The associated  \textit{Technique} is T1490 - Inhibit System Recovery, through which adversaries delete or disable built-in recovery features. The corresponding  \textit{Procedure} is the execution of ``\texttt{wmic shadowcopy delete}'', by which WannaCry removes Volume Shadow Copies to prevent file restoration and complicate incident response.}
 MITRE ATT\&CK comprises 15 tactics, 222 techniques, and 475 sub-techniques. These are linked to 182 threat groups, 884 malware families (spanning all categories, not exclusively fileless), and 97 tools~\cite{mitre2026v19}. 
%\hlg{In the ATT\&CK framework, tools are commercial, open-source, built-in, or publicly available software that can be used by defenders, penetration testers, or adversaries alike, such as the credential-dumping utility Mimikatz or the remote-execution utility PsExec, whereas malware denotes software intended for malicious purposes.}

Even though fileless malware does not rely on disk artifacts to operate, its behavior can still be observed and explained by using MITRE ATT\&CK techniques. Therefore, we leverage the Enterprise domain of the MITRE ATT\&CK framework, which covers Windows hosts and is therefore the most relevant to MalAgent.

%In MalAgent, the malicious behaviors are explained based on MITRE ATT\&CK techniques.

\subsection{LLMs, AI Agents and RAG \label{rag}}
Large language models (LLMs) are a subset of generative AI tools that focus on understanding, manipulating, and responding in human natural language \cite{nguyen2025llms}. 

They have demonstrated strong performance on malware detection tasks \cite{rondanini2026malware}. A single LLM can reason step by step \cite{wei2022chain},  and be grounded in external knowledge through RAG. An AI agent builds on these capabilities by embedding the LLM in an iterative loop in which it can invoke tools (e.g., retrieval or log search), observe their results, and refine its output, rather than producing a single-pass generation \cite{yao2022react}. 
%\hlg{More generally, an AI agent is an LLM-powered system designed to execute goal-directed tasks within digital environments, with the ability to process unstructured inputs, make decisions based on contextual information, and operate autonomously with minimal human intervention \cite{sapkota2025ai}.}
 A multi-agent system organizes a complex task into multiple specialized agents, where each agent is assigned a distinct responsibility and equipped with the tools relevant to it.%  For example, given the query \textit{"Analyze this Sysmon event sequence,"} a plain LLM can only respond based on its pretrained knowledge without accessing the actual event log. In contrast, an agentic system can assign an agent to search and analyze the events, then an agent to cross-check the prediction before producing a final output. 

RAG is a technique that grounds LLMs' output in an external knowledge base instead of solely relying on their pretrained data \cite{lewis2020retrieval}. The knowledge base is stored as a vector database, where each entry $D_i$ represents a text chunk drawn from a domain-specific corpus (e.g., scientific articles, clinical guidelines, or product documentation), encoded as a dense numeric vector using a text embedding model. Text embedding models are neural networks that convert text into dense, numeric vectors (lists of numbers) that capture semantic meaning, enabling the identification of similarities among documents, phrases, or words \cite{cao2024recent}. Given an input sequence $S$, RAG retrieves the top-$q$ most semantically similar entries from a vector database and injects them into the 
model prompt as context before generating the output response. %Similarity between the input sequence $S$ and stored entries is computed in a shared embedding space. %Both the sequence $S$ and each knowledge base entry $D_i$ are encoded into numeric vectors using a text embedding model. 
The input sequence $S$ is encoded into a shared embedding space, and the similarity between $S$ and each knowledge base text chunk $D_i$ is computed using cosine similarity. A score of 1 indicates an identical direction in the embedding space, reflecting high semantic similarity. In MalAgent, RAG supplies the LLM with domain-specific security knowledge at inference time. The knowledge base is built from MITRE ATT\&CK technique descriptions (Section~\ref{mitre}). Given a natural-language description of the behavior exhibited by a process, RAG retrieves the attack techniques whose descriptions are most semantically similar to it. These techniques are provided to the LLM as context, so that the verdict and its justification are grounded in documented attack techniques rather than only in the LLM's pretrained knowledge. How the knowledge base is populated and extended during operation is detailed in Section \ref{method_main}.
%:
%\begin{equation}
%  \text{sim}(S, D_i) = 
 % \frac{\mathbf{s} \cdot \mathbf{d}_i}
%  {\|\mathbf{s}\| \, \|\mathbf{d}_i\|}
%  \label{eq:cosine}
%\end{equation}

%where $\mathbf{s}, \mathbf{d}_i \in \mathbb{R}^n$ are the embedding vectors of the $S$ and knowledge base entry $D_i$, respectively. 

\section{MalAgent Pipeline \label{method_main}}
\begin{figure*}[!t]
    \centering
    \includegraphics[width=1\linewidth]{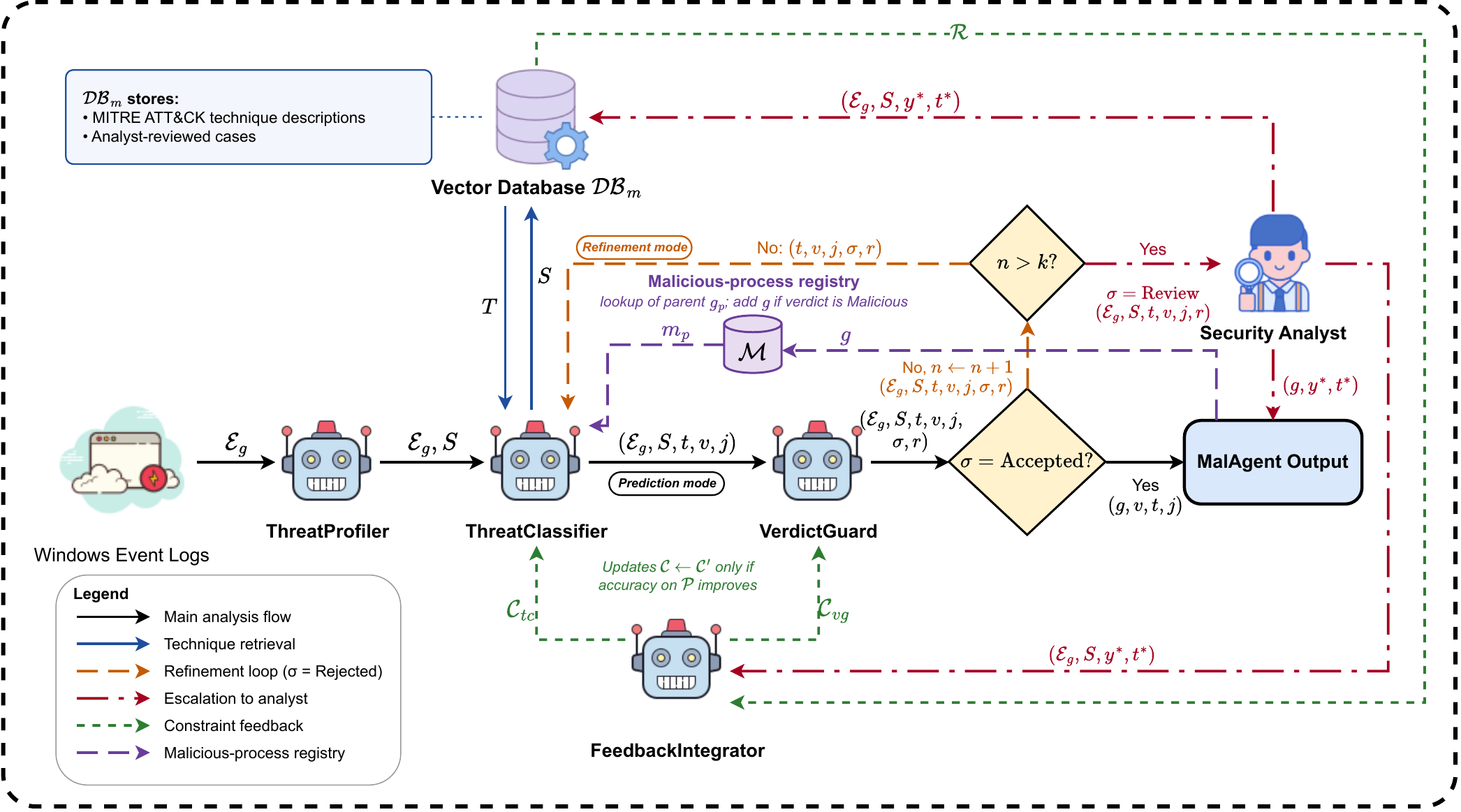}
    \caption{The overall flow of MalAgent.}
    \label{fig:flow}

\end{figure*}

Figure \ref{fig:flow} shows the MalAgent pipeline, which utilizes multiple specialized agents. Let $\mathcal{L}$ denote the LLM that serves as the backbone of MalAgent, and let $\mathcal{E} = \{e_1, e_2, \ldots, e_N\}$ denote the full sequence of raw Windows events captured from a host. A single run of MalAgent takes as input one process event sequence $\mathcal{E}_g = \{e_i \in \mathcal{E} \mid \mathrm{guid}(e_i) = g\}$, i.e., all events in $\mathcal{E}$ with \texttt{ProcessGuid}~$g$.  Each $\mathcal{E}_g$ is analyzed independently.  In addition, MalAgent maintains a malicious \texttt{ProcessGuid} list $\mathcal{M}$, which records the \texttt{ProcessGuid}s of all sequences whose final verdict is \textsc{Malicious}. This list is consulted at the start of each run to set the parent flag $m_p$ (defined below), so that child processes inherit malicious context from their parent. 

Given  $\mathcal{E}_g$,  the first agent to be executed is ThreatProfiler, which prompts $\mathcal{L}$ to summarize $\mathcal{E}_g$ into a summary $S$ that describes the observed behavior of $\mathcal{E}_g$ with its key indicators (e.g., command lines, file and registry modifications, and network connections). Because ATT\&CK techniques are described at a high level of abstraction, $S$ is semantically closer to these descriptions than raw event logs are, allowing MalAgent to retrieve more relevant ATT\&CK techniques and analyst-reviewed cases from the vector database $\mathcal{DB}_m$.  
ThreatClassifier (Section~\ref{ag2}) receives as input  both  $\mathcal{E}_g$ and $S$, and   it first retrieves from $\mathcal{DB}_m$ the top-$q$ entries $T = \{\tau_1, \tau_2, \ldots, \tau_q\}$ which are most semantically similar to $S$. Second, it examines the process lineage of $\mathcal{E}_g$. Let $g_p$ denote the \texttt{ParentProcessGuid} of $\mathcal{E}_g$. ThreatClassifier sets the parent flag $m_p = 1$, if $g_p \in \mathcal{M}$, i.e., the parent process was previously judged malicious, and $m_p = 0$ otherwise.
Given $S, T, m_p$, and $\mathcal{E}_g$, ThreatClassifier then prompts $\mathcal{L}$ to generate a binary verdict $v  \in \{\textsc{Malicious}, \textsc{Benign}\}$ on the maliciousness of the input process event sequence, a natural language justification $j$ explaining the reasoning behind the verdict $v$, and a set of MITRE ATT\&CK technique identifiers $t$ that match the observed behavior. A further agent,  VerdictGuard (Section~\ref{ag3}), then verifies the received prediction $(v,t,j)$ by prompting $\mathcal{L}$ to cross-check $j$ and $t$ against $\mathcal{E}_g$, generating a verification status $ \sigma \in \{\textsc{Accepted},\textsc{Rejected}\}$, a verification confidence level $\theta \in \{\textsc{Low},\textsc{Medium},\textsc{High}\}$, and a plain text verification justification $r$ for the generated status. This step ensures that the final output is grounded in observed evidence rather than hallucinated artifacts. If $\sigma = \textsc{Accepted}$ and $\theta \in \{\textsc{Medium}, \textsc{High}\}$, the final output of MalAgent is $(v, t, j)$. If $\sigma = \textsc{Accepted}$ but $\theta = \textsc{Low}$, the case is escalated directly to a security analyst (we denote this escalation path as the \textsc{Review} status, i.e., $\sigma = \textsc{Review}$, distinguishing it from $\sigma = \textsc{Accepted}$ with medium or high confidence), since the evidence within $\mathcal{E}_g$ is insufficient for a confident decision. If $\sigma = \textsc{Rejected}$, $(v, t, j, \sigma, r)$ is fed back to ThreatClassifier for reclassification. This loop repeats until the prediction is accepted with medium or high confidence, or the number of retry rounds $n$ reaches the retry budget $k$, at which point the case is escalated to \textsc{Review} status, and $(\mathcal{E}_g, S, v, t, j, r)$ is forwarded to a security analyst for manual examination. The analyst manually assigns a classification label $y^{*} \in \{\textsc{Malicious}, \textsc{Benign}\}$, and  a set of ATT\&CK technique identifiers $t^{*}$. 
In this case, the final output of MalAgent is $(y^{*}, t^{*})$.  Whenever the final verdict, $v$ or $y^{*}$, is \textsc{Malicious}, $g$ (the \texttt{ProcessGuid} of the analyzed sequence) is added to $\mathcal{M}$, so that subsequent runs on the child processes of $\mathcal{E}_g$ can take it into account. The analyst also stores the reviewed case $(\mathcal{E}_g, S, y^{*}, t^{*})$ in $\mathcal{DB}_m$. We denote by $\mathcal{R} \subseteq \mathcal{DB}_m$ the set of all analyst-reviewed cases. These cases are retrieved by ThreatClassifier alongside ATT\&CK entries via cosine similarity at inference time. Then the analyst passes the reviewed case to the FeedbackIntegrator (Section~\ref{ag4}) agent, which prompts $\mathcal{L}$ to generate new behavioral constraints $\mathcal{C}_{\text{new}} = (\mathcal{C}_{tc}, \mathcal{C}_{vg})$  for ThreatClassifier and VerdictGuard, respectively. Behavioral constraints are natural-language rules embedded in the prompt that restrict each agent's decisions, e.g., preventing ThreatClassifier from classifying a process as malicious solely based on its name without supporting behavioral evidence. The revision is done only if it improves accuracy on $\mathcal{R} \subseteq \mathcal{DB}_m$, the set of all analyst-reviewed cases from the vector database. Otherwise, the current constraints remain active.

Before describing the agents in detail, the next sections describe vector database construction (Section~\ref{dbc}) and prompt design (Section~\ref{prompt_dg}). %Finally, an end-to-end trace of MalAgent execution on a real process sequence is presented in Example \ref{case_study}. 

\subsection{Vector Database Construction \label{dbc}}

To ground MalAgent's reasoning in external knowledge, we utilize RAG with a vector database $\mathcal{DB}_m$. Initially,  $\mathcal{DB}_m$ is built from the MITRE ATT\&CK Enterprise (Section~\ref{mitre}), which includes known adversary techniques and sub-techniques with their descriptions observed across real intrusions. We treat techniques and sub-techniques uniformly: each technique (e.g., T1055) and each sub-technique (e.g., T1055.001) is indexed as a separate entry. For each  MITRE ATT\&CK Enterprise technique $t_i$, we encode its description $D_i$ into a dense vector $\mathbf{d}_i$ using a pretrained embedding model (see Section~\ref{cf}). Since every ATT\&CK technique describes adversarial behaviors, its label is set to $y_i = \textsc{Malicious}$. Its event sequence is empty, $\mathcal{E}_i = \varnothing$, because it does not originate from an observed process. The initial database is thus:
\begin{equation}
    \mathcal{DB}_m = \{(\mathbf{d}_i, D_i, t_i, y_i, \mathcal{E}_i)\}_{i=1}^{m},
\end{equation}
where $m$ is the total number of indexed ATT\&CK techniques and sub-techniques. 
%:
%\begin{equation}
 %   T = \operatorname*{top\text{}}_{q} \Big\{ (\mathbf{d}_i, D_i, t_i) \in \mathcal{DB}_m \;\Big|\; \text{sim}(\mathbf{s}, \mathbf{d}_i) \Big\}.
%\%end{equation}
%The retrieved technique descriptions $T$ are passed to ThreatClassifier (Section \ref{ag2}), allowing  ThreatClassifier to make the decision grounded in real-world malicious behaviors and reducing the risk of $\mathcal{L}$ fabricating technique identifiers absent from the ground-truth taxonomy.
Additionally, $\mathcal{DB}_m$ is continuously updated through the human review mechanism. When a case is escalated to $\sigma = \textsc{Review}$, the case is reviewed by a security analyst, then appended to $\mathcal{DB}_m$ along with the case's behavioral summary $S$, its encoded dense vector $\mathbf{s}$, assigned label $y^*$, confirmed technique identifier $t^*$ ($t^{*} = \varnothing$ if the case is benign), and its process event sequence $\mathcal{E}_g$:
\begin{equation}
    \mathcal{DB}_m \leftarrow \mathcal{DB}_m \cup \{(\mathbf{s}, S, t^{*}, y^{*}, \mathcal{E}_g)\},
\end{equation}
%Figure~\ref{sys_exmp} illustrates the structure of $\mathcal{DB}_m$. Only $D_i$ and $S$ are embedded; the remaining fields are stored alongside each entry. Both entry types share a common five-field format (embedding vector, text, technique id, label, event sequence). For  ATT\&CK entries, the event sequence field is $\varnothing$, while for analyst-reviewed entries it stores the actual $\mathcal{E}_g$. The reviewed entries form the set $\mathcal{R} \subseteq \mathcal{DB}_m$ used by FeedbackIntegrator (Section~\ref{ag4}) to evaluate candidate constraint revisions, allowing MalAgent to adapt to its deployment environment over time. 
%\begin{figure*}[!htbp]
    %\centering
   % \includegraphics[width=\linewidth]{Figures/vector_DB.pdf}
  %  \caption{An example of the vector database structure.}
 %   \label{sys_exmp}
%\end{figure*}

At inference time, given the behavioral summary $S$ generated by ThreatProfiler (see Section~\ref{ag1}), we encode $S$ into a dense vector $\mathbf{s}$ and retrieve from $\mathcal{DB}_m$ the top-$q$ entries $T$ (ATT\&CK technique descriptions and any semantically similar analyst-reviewed cases) based on the cosine similarity score (see Section \ref{rag}) between $\mathbf{s}$ and each vector $\mathbf{d}_i$.

\subsection{Prompt Design \label{prompt_dg}}
As demonstrated in prior work \cite{white2023prompt,schmidt2024towards}, the style of the prompt can largely impact the quality of an LLM's response. Thus, prompt design is a critical component of an agentic system. Each agent in MalAgent follows a structured prompt comprising five components: \textit{Role (R), Instruction (I), Reasoning Chain (RC), Output Specification (O),  and  Behavioral Constraints (C)}. %, as illustrated in Figure~\ref{fig:prompt}. 

The \textit{Role} component is shared, as all agents operate as threat intelligence analysts within the same security context. In contrast, the \textit{Instruction} component diverges per agent, reflecting each agent's distinct responsibility in the pipeline: summarization, classification, verification, and refinement, respectively. 
LLMs produce more reliable outputs when guided through explicit reasoning steps~\cite{wei2022chain}. Thus, the \textit{Reasoning Chain} component provides a detailed step-by-step guide on how each agent should execute its assigned task. Each agent follows a distinct sequence of steps tailored to its role. 
Without a constrained output, LLM responses will vary during multiple runs, making it difficult to parse the output for the 
next stage. For instance, an unconstrained ThreatClassifier agent may return plaintext rather than a structured JSON object, causing downstream parsing failures in VerdictGuard. Therefore, the \textit{Output Specification} component restricts the output of each agent to a fixed JSON structure format with specific variables for each agent,  ensuring that outputs are consistently parseable by the next stage in the pipeline. To explicitly prohibit each agent from taking actions outside its designated role, the \textit{Behavioral Constraints} component enforces key behavioral constraints. The Behavioral Constraints of ThreatClassifier and VerdictGuard are dynamic and can be updated by FeedbackIntegrator during runtime.

Details about the  Role, Instruction, Output Specification, and Behavioral Constraints components of the prompt are provided in the supplementary material, whereas the  Reasoning Chain component for each agent is described in the following subsections,
%for each agent (Subsections~\ref{ag1}--\ref{ag4}), 
since it defines the step-by-step procedure that guides the agent's decision and is therefore central to understanding how each agent works.
% to reflect the specific characteristics of the deployment environment, with different versions $\mathcal{C}^{(0)}, \mathcal{C}^{(1)}, \ldots, \mathcal{C}^{(m)}$, where $\mathcal{C}^{(0)}$ is the initial version and $m$ indexes the most recently committed version. The full prompt is provided in Appendix \ref{prompt}.

%\begin{figure}[h]
    %\centering
    %\includegraphics[width=1\linewidth]{Figures/example_prompt.pdf}
    %\caption{Prompt structure for each MalAgent agent. 
    %The Role component is shared across all agents; 
   % Role, Instruction, Reasoning Chain, Output Specification, and Behavioral Constraints are 
  %  tailored to each agent's responsibility in the pipeline.}
 %  \label{fig:prompt}
%\end{figure}

\subsection{ThreatProfiler \label{ag1}} 
\begin{figure}[!htbp]
    \centering
    \includegraphics[width=\columnwidth]{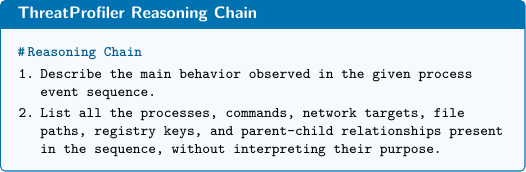}
    \caption{ThreatProfiler reasoning chain.}
    \label{fig:threatprofiler_rc}
\end{figure}

Directly retrieving similar information through  RAG starting from $\mathcal{E}_g$ is inefficient due to substantial noise and low signal that lead to a significant degradation in model performance (see the ablation study in Section \ref{ab}). For example, fileless malware that extracts user credentials from LSASS memory via \texttt{rundll32.exe} will generate numerous routine LSASS events alongside a single critical event that records the malicious injection, making it difficult to accurately retrieve similar behaviors from the vector database.  To address this, ThreatProfiler prompts $\mathcal{L}$ to generate a concise behavioral summary $S$ based on the received process event sequence $\mathcal{E}_g$, describing the observed behavior. In the above example, the summary $S$ would read: \textit{``\texttt{rundll32.exe} opened a handle to \texttt{lsass.exe} and read its process memory. This access occurred once within the sequence, alongside many other LSASS-related events from routine system processes.''} By using this summary, ThreatClassifier easily retrieves the matching technique T1003.001\footnote{\url{https://attack.mitre.org/techniques/T1003/001/}} from the vector database, whose description reads: \textit{``Adversaries may attempt to access credential material stored in the process memory of the Local Security Authority Subsystem Service (LSASS). Built-in Windows tools such as comsvcs.dll and rundll32 can be leveraged''}.
To generate $S$, ThreatProfiler prompts $\mathcal{L}$ to follow the reasoning chain reported in Figure~\ref{fig:threatprofiler_rc}. 

%Figure~\ref{fig:example} (ThreatProfiler 1, 2) shows an example to illustrate this transformation. The input consists of two events sharing the same ProcessGuid: a \textit{ProcessCreate} event recording \textit{powershell.exe} launched by \textit{cmd.exe} with execution-policy bypass flags and a Base64-encoded command, followed by a \textit{FileCreate} event writing a transient script to \textit{\%TEMP\%}. Analyzed in isolation, either event is ambiguous — encoded PowerShell arguments appear in legitimate administrative automation, and TEMP file writes are routine. However, the ProcessGuid grouping exposes the full behavioral chain, allowing ThreatProfiler to reason over the complete sequence. The resulting summary attributes the behavior to deliberate obfuscation under Administrator privileges, and assigns a HIGH maliciousness level based on the co-occurrence of four signals: execution-policy bypass, Base64 encoding, elevated privilege, and transient artifact creation.

\subsection{ThreatClassifier \label{ag2}}

% ThreatClassifier is the core reasoning component of MalAgent, responsible for mapping behavioral summaries $S$ to specific MITRE ATT\&CK techniques $t$ and issuing a binary  MALICIOUS or BENIGN verdict $v$ along with an auditable justification $j$.  Instead of relying solely on the pretrained data of the reasoning model for prediction, which is inherently unreliable and prone to hallucination (see Section \ref{ab}), ThreatClassifier grounds the classification in the official MITRE ATT\&CK by employing a retrieval-augmented approach. In particular,  ThreatClassifier retrieves the top-$q$ \hl{entries} $T$ from $\mathcal{DB}_m$ (See Section \ref{dbc}) that are semantically similar to the input behavior summary, using them for technique mapping and evidence for classification. \hl{By explicitly retrieving database entries,} the ThreatClassifier ensures that the mapping from observed system behaviors to the ATT\&CK taxonomy is strictly evidence-based.

Relying solely on a pretrained LLM for technique selection is unreliable and prone to hallucination (see Section~\ref{ab}). ThreatClassifier therefore grounds its classification in the official MITRE ATT\&CK by explicitly retrieving the top-$q$ entries $T$ from $\mathcal{DB}_m$ (see Section~\ref{dbc}), ensuring the mapping from observed behaviors to the ATT\&CK taxonomy is strictly evidence-based. ThreatClassifier operates in two modes: \textbf{Prediction} and \textbf{Refinement} (see Figure~\ref{fig:flow}).

\begin{figure}[!htbp]
    \centering
    \includegraphics[width=\columnwidth]{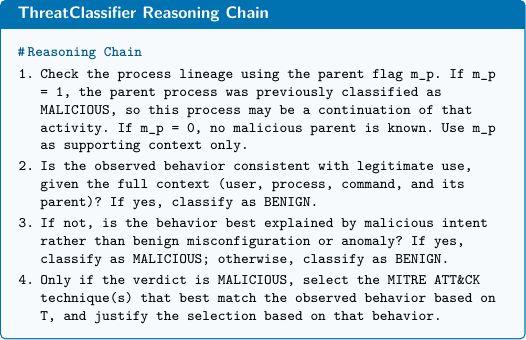}
    \caption{ThreatClassifier reasoning chain.}
    \label{fig:threatclassifier_rc}
\end{figure}

 \textbf{Prediction}. Given the behavioral summary $S$, the retrieved candidates $T$, the parent flag $m_p$, and the process event sequence $\mathcal{E}_g$, ThreatClassifier prompts $\mathcal{L}$ to follow the structured reasoning chain reported in Figure~\ref{fig:threatclassifier_rc} to produce the output tuple $(v, t, j)$.

\begin{figure}[!htbp]
    \centering
    \includegraphics[width=\columnwidth]{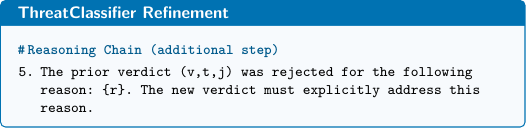}
    \caption{ThreatClassifier refinement step.}
    \label{fig:threatclassifier_refine}
\end{figure}

\textbf{Refinement}. If VerdictGuard issues $\sigma = \textsc{Rejected}$, ThreatClassifier enters the refinement mode. In addition to the standard inputs of Prediction mode,  ThreatClassifier receives from VerdictGuard the rejected output $(v, t, j)$ and the rejection reason $r$. ThreatClassifier reuses the candidate techniques $T$ retrieved in the Prediction mode and prompts $\mathcal{L}$ to follow the same reasoning chain, extended with the additional step shown in Figure~\ref{fig:threatclassifier_refine}.

%, the new verdict must address VerdictGuard's rejection reason $r$.

%\hlg{The output of ThreatClassifier includes a verdict $v$, a set of technique identifiers $t$, and a justification $j$, along with the original $\mathcal{E}_g$, which are then passed to VerdictGuard for verification.}

\subsection{VerdictGuard \label{ag3}}

\begin{figure}[!htbp]
    \centering
    \includegraphics[width=\columnwidth]{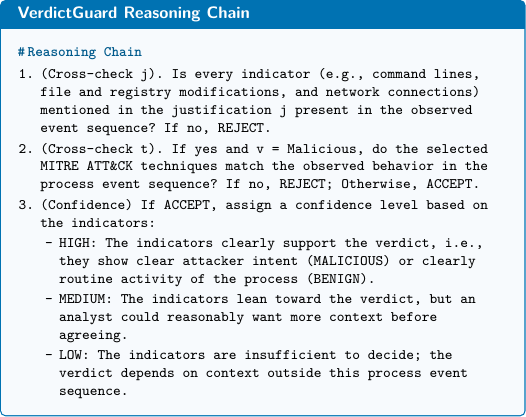}
    \caption{VerdictGuard reasoning chain.}
    \label{fig:verdictguard_rc}
\end{figure}

% VerdictGuard is the third stage of the MalAgent pipeline, functioning as a verification layer designed to correct hallucinated or inconsistent classifications generated by ThreatClassifier.
% Input of VerdictGuard is the verdict $v$, justification $j$, and technique id $t$ from ThreatClassifier, plus the process event sequence $\mathcal{E}_g$, whereas the output is the verification status $\sigma$, the verification justification $r$, and the confidence level of verification $\theta$.
Since ThreatProfiler may introduce hallucinations during summarization, errors can propagate silently through ThreatClassifier without an explicit verification step.
VerdictGuard addresses this by prompting $\mathcal{L}$ to conduct two checks by following the reasoning chain illustrated in Figure~\ref{fig:verdictguard_rc}. 

A verdict is accepted only when two conditions are jointly satisfied. Because the technique check applies only to \textsc{Malicious} verdicts, a \textsc{Benign} verdict is verified only against the indicators cited in $j$. Therefore, VerdictGuard mainly guards against unsupported \textsc{Malicious} verdicts, while doubtful \textsc{Benign} verdicts are caught only through a low confidence level $\theta$.  If any evidence is absent or inconsistent with the process event sequence, the verdict is rejected. %$$ \hlg{If a verdict is rejected by VerdictGuard, the rejection reason and the previous ThreatClassifier output are returned to ThreatClassifier, which produces a revised prediction informed by VerdictGuard's feedback. If the number of retry rounds $n$ reaches the retry budget $k$, the case is escalated to human review, $\sigma$=\textsc{Review}. The security analyst then investigates this case, assigns a label $y^*$, and a technique identifier $t^*$. The summary $S$, $\mathcal{E}_g$, $y^*$ and $t^*$ are stored in the vector database, while  $(\mathcal{E}_g, S, y^{*}, t^{*})$ is forwarded to FeedbackIntegrator.} 

%Figure~\ref{fig:example} (VerdictGuard 6) shows an example of VerdictGuard rejecting a verdict. ThreatClassifier issued a \texttt{MALICIOUS} verdict with technique T1059.001, citing base64-encoded commands and execution policy bypass flags as evidence of deliberate obfuscation. VerdictGuard then applies its two grounding checks. First, the Evidence Grounding check passes, as all cited processes, namely \texttt{powershell.exe} launched by \texttt{cmd.exe}, are present in the observed event sequence. However, the Technique Grounding check fails because T1059.001 alone does not fully capture the observed behavior — the Base64-encoded command with \texttt{-ExecutionPolicy Unrestricted} indicates obfuscation that goes beyond standard PowerShell execution and should be attributed to an additional technique. VerdictGuard therefore rejects the verdict and returns the rejection reason $r$ to ThreatClassifier for refinement. Without this verification stage, the pipeline would produce a false positive.

%\begin{figure*}
 %   \centering
  %  \includegraphics[width=0.8\linewidth]{Figures/output_example.pdf}
   % \caption{Example input and output through three agents}
    %\label{fig:example}
%\end{figure*}

\subsection{FeedbackIntegrator \label{ag4}}

% FeedbackIntegrator plays an important role in MalAgent, enabling MalAgent's ability to adapt during inference time to the specific characteristics of its deployment environment, using feedback from human-reviewed cases. While MalAgent achieves competitive performance initially, each deployment environment has its own specific characteristics. For example, system scanning behavior can be conducted by an administrator but can also be leveraged by fileless malware. This ambiguity can lead to repeated rejections and require frequent human review. This agent enables the system to learn from human-reviewed samples and refine the behavioral constraints of ThreatClassifier and VerdictGuard.
Each deployment environment has its own behavioral patterns that can confuse MalAgent. For example, system scanning activity is legitimately performed by administrators yet is also a hallmark of fileless malware reconnaissance, leading to repeated rejections and frequent human review. FeedbackIntegrator addresses this by learning from human-reviewed cases to refine the behavioral constraints of ThreatClassifier and VerdictGuard.
%(Section~\ref{prompt_dg}). 

\begin{algorithm}[ht]
\footnotesize
\caption{FeedbackIntegrator Update Cycle}
\label{alg:feedback_integrator}
\begin{algorithmic}[1]
\STATE \textbf{Input:} current constraints $\mathcal{C} = (\mathcal{C}_{tc}, \mathcal{C}_{vg})$; new reviewed case $(\mathcal{E}_g, S, y^{*}, t^{*})$; reviewed cases $\mathcal{R}$ stored into $\mathcal{DB}_m$
%\STATE \textbf{Output:} \hl{(possibly)} updated constraints $\mathcal{C}$ \hl{(updated in-place via $\mathcal{C} \gets \mathcal{C}'$ only when the revision improves accuracy; otherwise $\mathcal{C}$ is unchanged)}
\STATE \textbf{Output:} updated constraints $\mathcal{C}_{\text{new}}$
\STATE Prompt $\mathcal{L}$ to generate a candidate revision $\mathcal{C}'$ from $\mathcal{C}$ and the new reviewed case (Figure~\ref{fig:feedback})
\FOR{each reviewed case in $\mathcal{R}$}
    \STATE Re-run ThreatClassifier and VerdictGuard under $\mathcal{C}$
    \STATE Re-run ThreatClassifier and VerdictGuard under $\mathcal{C}'$ 
\ENDFOR
\STATE Compute the accuracy on $\mathcal{R}$ under $\mathcal{C}$ and  $\mathcal{C}'$
\IF{the accuracy under $\mathcal{C}'$ is higher than that under $\mathcal{C}$}
    %\STATE $\mathcal{C} \gets \mathcal{C}'$ and update the constraints to both agents
    \STATE $\mathcal{C}_{\text{new}} \gets \mathcal{C}'$; update constraints to both agents
\ELSE
    \STATE $\mathcal{C}_{\text{new}} \gets \mathcal{C}$
\ENDIF
%\RETURN $\mathcal{C}$
\RETURN $\mathcal{C}_{\text{new}}$
\end{algorithmic}
\end{algorithm}

\begin{figure}[!htbp]
    \centering
    \includegraphics[width=\columnwidth]{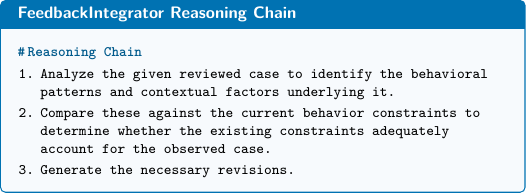}
    \caption{FeedbackIntegrator reasoning chain.}
    \label{fig:feedback}
\end{figure}

Algorithm~\ref{alg:feedback_integrator} summarizes the full FeedbackIntegrator update cycle. 
%FeedbackIntegrator maintains the current version of ThreatClassifier and VerdictGuard constraints, namely $\mathcal{C} = (\mathcal{C}_{tc}, \mathcal{C}_{vg})$, and then updates $\mathcal{C}_{tc}$ to ThreatClassifier and $\mathcal{C}_{vg}$ to VerdictGuard, respectively. 
Its inputs are the current constraints $\mathcal{C}$, the reviewed cases $\mathcal{R}$ retrieved from $\mathcal{DB}_m$, and the new reviewed case $(\mathcal{E}_g, S, y^{*}, t^{*})$ from the analyst (line 1). 
FeedbackIntegrator first prompts $\mathcal{L}$ to generate a candidate revision $\mathcal{C}'$ of the constraints by following the reasoning chain in Figure~\ref{fig:feedback} (line~3). To evaluate $\mathcal{C}'$, it re-runs ThreatClassifier (Section~\ref{ag2}) and VerdictGuard (Section~\ref{ag3}) on every case in $\mathcal{R}$, once under $\mathcal{C}$ and once under $\mathcal{C}'$ (lines~4--7). The rerun follows the same pipeline described in Section \ref{method_main} with FeedbackIntegrator disabled. If the classification accuracy on $\mathcal{R}$ (fraction of cases whose predicted verdicts match the analyst label $y^*$) under $\mathcal{C}'$ is higher than under $\mathcal{C}$, then $\mathcal{C}_{\text{new}} \gets \mathcal{C}'$ (line 10) and the revised constraints are propagated to both agents. Otherwise, $\mathcal{C}_{\text{new}} \gets \mathcal{C}$ (line 12) and the original constraints remain active.

%\subsection{Example: End-to-End Pipeline Trace}
%\label{sec:case_study}

\begin{example} \label{case_study}

Table~\ref{tab:case_study_remcos} illustrates an end-to-end trace of a false positive case in which legitimate administrator behavior is mistaken for malicious behavior, and how MalAgent resolves it through human review and FeedbackIntegrator. The input $\mathcal{E}_g$ (row~1) is a benign process sequence from the Fileless Malware dataset \cite{splunk}, in which an administrator opens the Sysmon configuration file \texttt{AttackRangeSysmon.xml} in Notepad++. ThreatProfiler summarizes $\mathcal{E}_g$ into a behavioral summary $S$ (row~2), which ThreatClassifier uses to retrieve the top-$q$ similar entries $T$ from $\mathcal{DB}_m$. Since the parent process is not in $\mathcal{M}$, the parent flag is $m_p = 0$ (row~3). ThreatClassifier reasons that adversaries may execute their own malicious payloads by hijacking vulnerable file path references and classifies $\mathcal{E}_g$ as \textsc{Malicious} with technique T1574.009 (row~4). VerdictGuard accepts this prediction, since every indicator cited in $j$ is present in $\mathcal{E}_g$, but assigns low confidence (row~5) because the same command line is equally consistent with routine administration, and the intent cannot be determined from $\mathcal{E}_g$ alone. Since $\sigma$ = \textsc{Accepted} and $\theta$ = \textsc{Low}, the case is escalated directly to a security analyst without entering the reclassification loop (row~6). The analyst labels $\mathcal{E}_g$ as \textsc{Benign}, and this label becomes MalAgent's output. The reviewed case is stored in $\mathcal{DB}_m$, and since $y^{*} = \textsc{Benign}$, $g$ is not added to $\mathcal{M}$ (row~7). Finally,  FeedbackIntegrator uses the reviewed case to revise the behavioral constraints of ThreatClassifier and VerdictGuard, and the revision is accepted (constraints updated for both agents) because re-running ThreatClassifier and VerdictGuard on all cases in $\mathcal{R}$ shows higher classification accuracy under the revised constraints than under the originals (row~8).% This example shows how the confidence level $\theta$ catches a prediction that is grounded in the evidence yet incorrect, and how FeedbackIntegrator turns the analyst's review into constraints that prevent the same behavior from being misclassified in future runs.

\begin{table*}[t]
\centering
\small
\begin{tabular}{>{\raggedright\arraybackslash}p{2.8cm}>{\raggedright\arraybackslash}p{9.3cm}}
\toprule
\textbf{Stage} & \textbf{Output} \\
\midrule
1. Input $\mathcal{E}_g$ &
\texttt{[ProcessCreate | EID:1] 2021-09-22 11:27:23} \newline
\texttt{ProcessGuid: xxx-xxx-xxx} \newline
\texttt{Process: notepad++.exe} \newline
\texttt{CmdLine: "\%PF\%\textbackslash Notepad++\textbackslash notepad++.exe" "\%PF\%\textbackslash ansible\textbackslash AttackRangeSysmon.xml"} \newline
\texttt{User: System\textbackslash Administrator [High]} \newline
\texttt{Parent: \%WIN\%\textbackslash explorer.exe} \newline
\texttt{ParentProcessGuid: yyy-yyy-yyy} \newline
\texttt{ParentCmd: \%WIN\%\textbackslash Explorer.EXE /NOUACCHECK} \\
\midrule
2. ThreatProfiler $\rightarrow S$ &
$S$ = \textit{``notepad++.exe was launched by explorer.exe under the Administrator account. In this sequence, the command line referenced AttackRangeSysmon.xml and the process was executed from the Notepad++ installation directory.''} \\
\midrule
3. Retrieved $T$ and parent lookup $m_p$ &
$T$ = T1574.009 (Hijack Execution Flow), T1547.001 (Registry Run Keys / Startup Folder), T1574.008 (Path Interception by Search Order Hijacking); \newline
$m_p = 0$ \\
\midrule
4. ThreatClassifier $\rightarrow$ $v, t, j$ \newline (attempt 1, $n=0$) &
$t$ = \{T1574.009\}; $v$ = \textsc{Malicious} \newline
$j$ = \textit{``The command line includes the Sysmon configuration file \%PF\%\textbackslash ansible\textbackslash AttackRangeSysmon.xml, showing that notepad++.exe is being invoked with an atypical argument that is characteristic of attempts to hijack Sysmon monitoring. This deviates from normal Notepad++ usage \ldots''} \\
\midrule
5. VerdictGuard $\rightarrow \sigma, \theta, r$ &
$\sigma$ = \textsc{Accepted}; $\theta$ = \textsc{Low}; $r$ = (empty) \\
\midrule
6. Status check &
$\sigma$ = \textsc{Accepted} but $\theta$ = \textsc{Low}: The case is escalated directly without reclassification ($\sigma$ = \textsc{Review}), and $(\mathcal{E}_g, S, v, t, j, r)$ is forwarded to a security analyst. \\
\midrule
7. Security Analyst $\rightarrow y^*, t^*$ &
$y^*$ = \textsc{Benign}; $t^* = \varnothing$ (an administrator opening the Sysmon configuration file in a text editor) \newline
$(y^*, t^*)$ is returned as MalAgent's output; $(\mathcal{E}_g, S, y^*, t^*)$ is stored in $\mathcal{DB}_m$ and passed to FeedbackIntegrator. Since $y^*$ = \textsc{Benign}, $g$ is not added to $\mathcal{M}$. \\
\midrule
8. FeedbackIntegrator $\rightarrow \mathcal{C}_{tc}, \mathcal{C}_{vg}$ &
$\mathcal{C}_{tc}$ = \textit{``BENIGN: notepad++.exe launched by explorer.exe under Administrator with command line referencing AttackRangeSysmon.xml is benign, reflecting normal utility use from the Notepad++ installation directory.''} \newline
$\mathcal{C}_{vg}$ = \textit{``VERIFY: Accept a prediction when the raw token evidence explicitly includes a ProcessCreate for notepad++.exe launched by explorer.exe under Administrator with command line referencing AttackRangeSysmon.xml, reflecting benign utility use.''} \newline
Both updates are applied since accuracy on $\mathcal{R}$ improves. \\
\bottomrule
\end{tabular}
\caption{End-to-end trace of MalAgent on a false positive case from the Fileless Malware dataset.}
\label{tab:case_study_remcos}
\end{table*}

\end{example}

\section{Experimental Results \label{experiment_}}
In this section, we first describe the hardware configuration and datasets we use in our experiments, then we analyze the sensitivity of hyperparameters and the selection of the backbone LLM. We report the results of our experimental comparison  against state-of-the-art approaches in Section~\ref{sota}, whereas Section~\ref{ab} reports the results of  an ablation study  conducted to evaluate the contribution of each component in MalAgent.
In Section~\ref{human_review}, we assess the performance improvement when integrating MalAgent with the human review mechanism. FeedbackIntegrator is disabled in all ablation configurations because it learns from the cases escalated by VerdictGuard, so its contribution is evaluated in a separate experiment. To assess MalAgent's generalization capability, we evaluate it on unseen malware families in Section~\ref{unseen_family}. Finally, in Section~\ref{quality_analysis}, we evaluate the quality of ThreatClassifier's justifications and ThreatProfiler's summaries.

\subsection{Configuration and Hyperparameter Settings \label{cf}}

%\textbf{LLMs and Baselines.} 
We conduct all experiments on a High-Performance Computing cluster equipped with an AMD EPYC 7742 64-core processor, 1\,TB of RAM, and NVIDIA A100 80\,GB GPUs, of which MalAgent uses two. The backbone LLM for MalAgent is Nemotron-3-Nano-30B~\cite{nano}, selected because it achieves the best base performance on the MITRE and Fileless Malware datasets (see Section~\ref{model_select}). We adopt BAAI/bge-large-en~\cite{xiao2024c} as the embedding model to encode text into a dense vector for RAG. 
%We set the retry budget $k=2$ because, in preliminary runs, the number of sequences still rejected by VerdictGuard drops to nearly zero after two retry rounds. The second round also adds little cost since only a few sequences are retried.
%We evaluate MalAgent against Graphite~\cite{wakodikar2024graphite} as the state-of-the-art baseline. To our knowledge, Graphite is the only published method that operates directly on Windows Sysmon event logs for fileless malware detection. Furthermore, we use SecureBERT as an LLM baseline model~\cite{aghaei2022securebert}. 
%Memory forensics approaches~\cite{singh2025unveiling, botacin2020near, liu2023mrm, case2020hooktracer} and disk-scanning methods~\cite{dambra2023decoding,li2025adversarially, alotaibi2025deep} are excluded from direct comparison,  as Windows event logs do not capture memory dumps or on-disk artifacts.
We evaluate MalAgent on three open datasets, namely the MITRE dataset~\cite{splunk}, the Fileless Malware dataset~\cite{splunk}, and the OpTC dataset~\cite{optc}. All datasets consist of raw Windows event logs in Sysmon format. Events are grouped by \texttt{ProcessGuid} and sorted by time. Sequences longer than 16 events are split with a sliding window of size 16 and stride 8, and each window is treated as an independent sequence.

The MITRE and Fileless Malware datasets are collected from the Splunk Attack Data Repository, a publicly available repository of curated datasets from attack executions in system log format. The MITRE dataset is generated using Atomic Red Team\footnote{\url{https://github.com/redcanaryco/invoke-atomicredteam}}, a framework that executes MITRE ATT\&CK-mapped adversarial techniques on Windows systems. We collected the Sysmon logs and constructed a dataset comprising 4,092 malicious and 2,766 benign process event sequences. The Fileless Malware dataset includes system events generated by executing various fileless malware families within Windows Server environments. We collected Sysmon logs based on malware-family-level samples targeting fileless execution, comprising 784 malicious and 465 benign process event sequences. The repository organizes the logs by ATT\&CK technique and malware family, so the attack executed in each log is known. However, each log also contains benign background activities. Therefore, we manually label each process event sequence based on the documented behavior of the executed attack. For the MITRE dataset, a sequence is labeled malicious if its processes and command lines match the commands specified in the corresponding Atomic Red Team test. For the Fileless Malware dataset, a sequence is labeled malicious if its behavior matches the behavior described in the MITRE ATT\&CK Software entry of the executed family~\cite{mitre2026v19} and in the Splunk dataset description\footnote{\url{https://research.splunk.com/attack_data/}}. All other sequences are labeled benign. The Sysmon log files used to construct both datasets are available in the repository~\cite{splunk}. %The details of these datasets are provided in Appendix~\ref{data}.

The OpTC dataset (H201 subset) is released by DARPA \cite{optc}. It includes a full attack chain in which the attacker leverages multiple fileless techniques across a large-scale enterprise environment of thousands of machines.  We use this dataset because many stages in the attack chain rely on fileless attack techniques, making it well-suited for fileless malware detection. H201 contains Windows event logs collected from host machine ID 201 during the period from 23 to 25 September 2019.  Due to computational overhead, we only evaluate the sequences of host 201 on the first day (23 September), which covers all attack stages executed on host 201 (11:23--14:06 EDT). %\hlg{The period consists almost entirely of fileless techniques: a PowerShell Empire stager launched from a downloaded batch file, a registry-based UAC bypass, in-memory credential dumping with Mimikatz, injection into LSASS, registry persistence, network discovery, and lateral movement via WMI.} This H201 subset contains 1,251 process event sequences, of which 672 are malicious and 579 benign, labeled according to the DARPA OpTC ground-truth attack annotations.
For this dataset, our aim is to detect malicious activity at the process-event sequence level rather than across the full end-to-end attack chain of an APT. The dataset is publicly available from \cite{majorczyk2025new}. Although OpTC was collected in 2019, it remains a widely used benchmark for host-based intrusion detection \cite{bilot2025sometimes,yan2026provagent,majorczyk2025new}, and the techniques observed on H201 (PowerShell-based execution, registry-based UAC bypass, LSASS credential dumping, registry persistence, and WMI-based lateral movement) are all still listed in the current release of MITRE ATT\&CK \cite{mitre2026v19}. Moreover, it provides a realistic attack scenario from an enterprise environment, in which the attack activity is mixed with benign background activity.
%Processing the full dataset ($\sim$1,TB across $\sim$500 hosts) was outside the scope of this work.

MalAgent relies on two parameters, namely the retry budget 
 $k$, which controls how many verification-retry rounds a rejected sequence receives before it is escalated for human review (see Section~\ref{method_main}), and $q$, which controls how many database entries (ATT\&CK technique descriptions and analyst-reviewed cases) are retrieved for each query (see Section~\ref{dbc}).
 We ran preliminary experiments on $k$ on the three datasets and observed that the number of sequences still rejected by VerdictGuard drops to nearly zero after two retry rounds. The second round also adds little cost, since only the few sequences rejected in the first round are retried.
Therefore, we set $k=2$, and we further evaluate the sensitivity of MalAgent to $q$. We vary $q$ from 1 to 9 with FeedbackIntegrator disabled, running the full pipeline on all three datasets. FeedbackIntegrator is disabled so that the vector database and the behavioral constraints remain identical for every value of $q$, i.e., the differences between runs can be attributed to $q$ alone and not to the reviewed cases accumulated during each run. Due to the computational cost, each value of $q$ is evaluated in a single run. %Therefore, the results for $q=3$ differ slightly from those of MalAgent in Table~\ref{tab:ablation}, which are averaged over three runs.
Table \ref{tab:q_ablation} provides MalAgent's accuracy, tokens used, and the percentage of correctly predicted techniques and tactics for different values of $q$. Since technique and tactic labels are only available for the MITRE and Fileless Malware datasets, these two columns are not reported for the H201 dataset. The accuracy varies only slightly as $q$ increases from 1 to 9, indicating that MalAgent's performance is only moderately sensitive to $q$. On H201, accuracy increases from 61.00\% at $q=1$ to 63.30\% at $q=3$ and stays between 62.70\% and 63.55\% for larger values. However, technique and tactic accuracy improve sharply when $q \geq 3$. For example, on the Fileless Malware dataset, $q=3$ improves tactic accuracy by 28.40 percentage points over $q=1$. Increasing $q$ to 7 or 9 further improves technique accuracy on Fileless Malware (up to 73.90\%) but brings little change on MITRE, while roughly doubling the number of tokens used. We therefore set $q=3$ for the subsequent experiments. 

%For the retry budget, $k$=2 achieves the best performance, while additional rounds tend to decrease the MalAgent's performance, and also increase inference cost. For top-$q$, accuracy peaks at $q$=3 with 80.44\%. Setting $q$=1 reduces accuracy by 2.9\%, as the correct technique is often absent from the single retrieved candidate, while larger values of $q$ gradually dilute the prompt with weakly related candidates that mislead technique selection.  Overall, the accuracy spread is 3.21\% across the $q$ sweep and 3.28\% across the $k$ sweep, indicating that MalAgent is only moderately sensitive to both hyperparameters. For the subsequent experiment, the hyperparameters $q$ and $k$ are set to 3 and 2, respectively.

%\input{tables/top_k}
\begin{table}[t]
\centering
\resizebox{\columnwidth}{!}{%
\begin{tabular}{ccccccc}
\toprule
\textbf{Dataset} & \textbf{$q$} & \textbf{Prompt Tokens} & \textbf{Accuracy} & \textbf{Technique} & \textbf{Tactic} \\
\midrule
\multirow{6}{*}{Fileless Malware}
 & 1 & 1010 & 89.30 & 17.60 & 47.70 \\
 & 2 & 2210 & 89.50 & 41.57 & 62.09 \\
 & 3 & 2963 & 89.70 & 65.90 & 76.10 \\
 & 5 & 3812 & 91.00 & 67.00 & 76.30 \\
 & 7 & 4826 & 90.00 & 70.45 & 77.20 \\
 & 9 & 5840 & 89.00 & 73.90 & 77.00 \\
\midrule
\multirow{6}{*}{MITRE}
 & 1 & 1200 & 90.02 & 49.40 & 70.30 \\
 & 2 & 1889 & 90.08 & 56.09 & 70.05 \\
 & 3 & 2543 & 90.11 & 64.40 & 75.60 \\
 & 5 & 3346 & 90.01 & 63.80 & 74.10 \\
 & 7 & 4391 & 90.15 & 64.25 & 73.52 \\
 & 9 & 5437 & 90.30 & 64.90 & 73.00 \\
\midrule
\multirow{6}{*}{H201}
 & 1 & 2735 & 61.00 & - & - \\
 & 2 & 3201 & 62.00 & - & - \\
 & 3 & 3718 & 63.30 & - & - \\
 & 5 & 4473 & 63.00 & - & - \\
 & 7 & 5447 & 63.55 & - & - \\
 & 9 & 6421 & 62.70 & - & - \\
\bottomrule
\end{tabular}%
}
\caption{Effect of $q$ on token usage and performance across datasets.}
\label{tab:q_ablation}
\end{table}

\subsection{Backbone LLM Selection \label{model_select}}
We evaluate four backbone LLMs to identify the model that best balances detection accuracy and operational efficiency within MalAgent. Candidate models are selected according to the following criteria: fewer than 40 billion parameters, native reasoning or chain-of-thought capability, open-weight availability, release in 2025 or later, and a ranking within the top 20 of the Artificial Analysis Intelligence Index\footnote{\url{https://artificialanalysis.ai/evaluations/artificial-analysis-intelligence-index}}. The limit of 40 billion parameters ensures that each model fits within the memory of the A100 80\,GB GPUs described in Section~\ref{cf}, as larger models would exceed the available GPU memory. Based on these criteria, we select Qwen3.5-27B~\cite{qwen3.5}, Phi-4-reasoning~\cite{phi4}, Gemma-4-31B~\cite{gemma}, and Nemotron-3-Nano-30B~\cite{nano}. Due to the computational cost, we evaluate the base performance of each model by directly feeding it the process event sequence $\mathcal{E}_g$ and prompting it to generate a verdict, without the other components of MalAgent. The results are presented in Table~\ref{tab:results}. Nemotron-3-Nano-30B achieves the best performance on the MITRE and Fileless Malware datasets, and its processing time per sequence is the lowest among all models. 
%This indicates that Nemotron-3-Nano-30B achieves the best balance between classification performance and inference efficiency. 
We therefore use Nemotron-3-Nano-30B as the backbone LLM of MalAgent in all the subsequent experiments.

\begin{table*}[htbp]
\centering
\footnotesize
\setlength{\tabcolsep}{4pt}
\begin{tabular}{llrrrrr}
\toprule
\textbf{Model} & \textbf{Dataset} & \textbf{Acc \%} & \textbf{Prec \%} & \textbf{Recall \%} & \textbf{F1 \%} & \textbf{Sec/sequence} \\
\midrule
\multirow{3}{*}{Nemotron-3-Nano-30B}
 & Fileless Malware & 80.52 & 91.29 & 77.64 & 83.91 & 0.30 \\ 
 & MITRE   & 88.99 & 88.16 & 93.73 & 90.86 & 0.27 \\ 
 & H201    & 42.47 & 71.87 & 18.41 & 29.32 & 0.33 \\ 
\midrule
\multirow{3}{*}{Qwen3.5-27B}
 & Fileless Malware & 69.08 & 98.28 & 54.48 & 70.10 & 0.41 \\
 & MITRE   & 85.35 & 98.17 & 77.57 & 86.66 & 0.49 \\
 & H201    & 37.69 & 79.44 & 5.83  & 10.87 & 0.56 \\
\midrule
\multirow{3}{*}{Gemma-4-31B}
 & Fileless Malware & 64.07 & 68.26 & 80.78 & 73.99 & 0.49 \\
 & MITRE   & 66.96 & 65.11 & 91.47 & 76.07 & 0.61 \\
 & H201    & 56.57 & 63.31 & 71.81 & 67.29 & 0.85 \\
\midrule
\multirow{3}{*}{Phi-4-reasoning}
 & Fileless Malware & 53.26 & 61.40 & 71.38 & 66.01 & 0.72 \\
 & MITRE   & 52.46 & 57.69 & 70.42 & 63.42 & 0.54 \\
 & H201    & 59.18 & 60.54 & 93.92 & 73.62 & 0.86 \\
\bottomrule
\end{tabular}
\caption{Base classification performance of the candidate backbone LLMs on each dataset.}
\label{tab:results}
\end{table*}

\subsection{Comparison with State-of-the-Art Approaches \label{sota}} 
\begin{table*}[!t]
\centering
\footnotesize
\setlength{\tabcolsep}{4pt}
\renewcommand{\arraystretch}{0.95}
\begin{tabular}{ccccccccc}
\toprule
\multirow{2}{*}{\textbf{Samples}} & \multicolumn{2}{c}{\textbf{MalAgent}} & \multicolumn{2}{c}{\textbf{Yang \& Hsu}~\cite{yang2026llm}} & \multicolumn{2}{c}{\textbf{Graphite}~\cite{wakodikar2024graphite}} & \multicolumn{2}{c}{\textbf{SecureBERT}~\cite{aghaei2025securebert}} \\
\cmidrule(lr){2-3}\cmidrule(lr){4-5}\cmidrule(lr){6-7}\cmidrule(lr){8-9}
 & Acc. & F1 & Acc. & F1 & Acc. & F1 & Acc. & F1 \\
\midrule
\multicolumn{9}{c}{\textit{Fileless Malware Dataset}} \\
2  & \textbf{90.79$\pm$0.86} & \textbf{93.29$\pm$0.65} & 84.09$\pm$3.68 & 87.65$\pm$3.90 & 40.79$\pm$1.39 & 16.31$\pm$1.71 & 37.82$\pm$1.40 & 36.91$\pm$1.78 \\
4  & \textbf{92.63$\pm$0.77} & \textbf{94.60$\pm$0.58} & 78.53$\pm$2.38 & 82.54$\pm$2.68 & 64.51$\pm$1.15 & 53.45$\pm$1.24 & 56.45$\pm$1.29 & 57.83$\pm$1.47 \\
6  & \textbf{94.47$\pm$0.67} & \textbf{95.90$\pm$0.51} & 77.52$\pm$3.91 & 82.08$\pm$4.21 & 88.22$\pm$0.90 & 90.58$\pm$0.77 & 75.08$\pm$1.17 & 78.74$\pm$1.16 \\
8  & \textbf{94.51$\pm$0.69} & \textbf{95.93$\pm$0.51} & 83.21$\pm$1.30 & 86.83$\pm$1.66 & 90.23$\pm$0.82 & 92.37$\pm$0.68 & 74.36$\pm$1.20 & 78.78$\pm$1.14 \\
10 & \textbf{94.55$\pm$0.66} & \textbf{95.96$\pm$0.50} & 85.02$\pm$2.72 & 88.05$\pm$2.69 & 90.32$\pm$0.74 & 92.16$\pm$0.58 & 73.64$\pm$1.22 & 78.82$\pm$1.12 \\
\multicolumn{9}{l}{\small\textit{Majority-class baseline (predict all malicious): Acc.\,=\,62.77\%, F1\,=\,77.13\%}} \\
\midrule
\multicolumn{9}{c}{\textit{MITRE Dataset}} \\
2  & \textbf{89.89$\pm$0.35} & \textbf{92.12$\pm$0.29} & 81.59$\pm$3.36 & 86.21$\pm$2.13 & 72.30$\pm$0.54 & 79.00$\pm$0.47 & 63.20$\pm$0.59 & 72.06$\pm$0.54 \\
4  & \textbf{90.33$\pm$0.32} & 92.43$\pm$0.30 & 90.30$\pm$0.28 & \textbf{93.47$\pm$0.41} & 77.96$\pm$0.49 & 82.56$\pm$0.44 & 68.79$\pm$0.55 & 76.73$\pm$0.48 \\
6  & \textbf{90.76$\pm$0.33} & \textbf{92.73$\pm$0.12} & 87.95$\pm$0.75 & 90.00$\pm$0.79 & 83.62$\pm$0.18 & 86.11$\pm$0.40 & 74.37$\pm$0.51 & 81.40$\pm$0.42 \\
8  & 90.73$\pm$0.36 & 92.72$\pm$0.22 & \textbf{91.40$\pm$0.43} & \textbf{92.77$\pm$0.46} & 83.50$\pm$0.23 & 85.98$\pm$0.41 & 81.57$\pm$0.45 & 86.02$\pm$0.39 \\
10 & 90.70$\pm$0.37 & 92.71$\pm$0.29 & \textbf{92.23$\pm$0.70} & \textbf{93.36$\pm$0.68} & 83.37$\pm$0.46 & 85.85$\pm$0.41 & 88.77$\pm$0.39 & 90.63$\pm$0.35 \\
\multicolumn{9}{l}{\small\textit{Majority-class baseline (predict all malicious): Acc.\,=\,59.67\%, F1\,=\,74.74\%}} \\
\midrule
\multicolumn{9}{c}{\textit{H201 Dataset}} \\
2  & 60.36$\pm$1.37 & 59.17$\pm$1.67 & \textbf{60.48$\pm$6.78} & \textbf{71.88$\pm$1.65} & 51.87$\pm$1.40 & 51.46$\pm$1.62 & 56.24$\pm$1.38 & 57.54$\pm$1.63 \\
4  & 61.69$\pm$1.35 & 63.88$\pm$1.53 & \textbf{67.81$\pm$3.13} & \textbf{67.32$\pm$6.24} & 61.44$\pm$1.38 & 55.76$\pm$1.80 & 60.19$\pm$1.39 & 57.56$\pm$1.74 \\
6  & \textbf{68.01$\pm$1.33} & \textbf{71.58$\pm$1.39} & 67.32$\pm$1.31 & 68.52$\pm$0.34 & 63.01$\pm$1.36 & 50.05$\pm$1.98 & 64.14$\pm$1.39 & 57.58$\pm$1.84 \\
8  & \textbf{69.46$\pm$1.31} & \textbf{73.52$\pm$1.32} & 67.12$\pm$0.46 & 69.13$\pm$0.50 & 63.54$\pm$1.38 & 55.70$\pm$1.86 & 64.10$\pm$1.39 & 60.63$\pm$1.74 \\
10 & \textbf{70.91$\pm$1.29} & \textbf{75.46$\pm$1.25} & 67.49$\pm$1.08 & 68.30$\pm$1.53 & 64.00$\pm$1.39 & 61.35$\pm$1.73 & 64.06$\pm$1.38 & 63.68$\pm$1.64 \\
\multicolumn{9}{l}{\small\textit{Majority-class baseline (predict all malicious): Acc.\,=\,53.72\%, F1\,=\,69.90\%}} \\
\bottomrule
\end{tabular}
\caption{Few-shot comparison with state-of-the-art approaches on the Fileless Malware, MITRE, and H201 datasets (all values in \%, mean $\pm$ std).}
\label{tab:exp1}\label{tab:exp1_fileless}\label{tab:exp1_mitre}\label{tab:exp1_h201}
\end{table*}

We evaluate MalAgent against two state-of-the-art approaches:  Graphite~\cite{wakodikar2024graphite}, which, % 
%To our knowledge, Graphite is the only published method that operates directly on Windows Sysmon event logs for fileless malware detection.
to our knowledge, is the only published supervised method that operates directly on Windows Sysmon event logs for fileless malware detection, and the approach proposed by Yang \& Hsu~\cite{yang2026llm}, which is the closest LLM-based approach that operates on Sysmon logs. 
Furthermore, we use SecureBERT as an LLM baseline model~\cite{aghaei2025securebert} because it was pretrained on a large cybersecurity corpus and has been widely used as a comparative baseline in cybersecurity text understanding and threat-intelligence-related benchmarking tasks \cite{park2023pretrained,briffa2026detecting}. 

We implement the approach of Yang \& Hsu with the same backbone LLM as MalAgent and follow the settings of the original paper, %
%in which process trees are built from Sysmon process creation events (Event ID 1) and the most similar MITRE ATT\&CK technique (top-1) is retrieved through RAG.
in which process trees are built only from Sysmon process creation events (Event ID 1), whereas MalAgent uses all Sysmon event types of a process (e.g., file, registry, and network events). In addition, the approach of Yang \& Hsu retrieves only the single most similar MITRE ATT\&CK technique through RAG (i.e., $q=1$), whereas MalAgent retrieves the top-3 entries. 
Finally, we use the publicly released source code of Graphite and SecureBERT with default settings. 

%
%As supervised approaches,
Since Graphite and SecureBERT are supervised approaches, they require a set of labeled samples for training, so the experiment is conducted in a few-shot setting, where models are trained with only a few samples. For each test scenario, we construct labeled sample sets consisting of 2, 4, 6, 8, and 10 process event sequences, randomly selected and excluded from evaluation. Each set contains an equal number of benign and malicious sequences. The sets are nested, i.e., the 4-sample set contains the 2-sample set, and so on. 
We note that a comparison against fully trained supervised models is outside the scope of this evaluation, since MalAgent targets the deployment scenario where little or no task-specific labeled data is available.
%Therefore, evaluating against a fully trained supervised model would address a different deployment scenario characterized by the availability of sufficient labeled training data.

To ensure a fair comparison, MalAgent receives the same samples as the in-context examples in ThreatClassifier's prompt, so no model parameters are updated. Similarly, the approach of Yang \& Hsu is training-free, so it receives the same samples as in-context examples. FeedbackIntegrator and the security analyst are disabled in this experiment because the human-review mechanism would continue to update MalAgent with reviewed samples during runtime, exceeding the fixed few-shot budget. %\hlg{Additionally, the reviewed samples are not suitable for training baseline models because they are uncertain cases that MalAgent decides lack sufficient evidence to generate a verdict. Traditional supervised models cannot replicate this selection process, so applying the same samples to them would not yield a comparable form of supervision.} 

Table~\ref{tab:exp1} shows the results of the comparison in terms of accuracy and F1-score, for the three considered datasets. For each dataset, Table~\ref{tab:exp1} also reports a majority-class baseline that predicts every sequence as malicious, since malicious sequences constitute the majority in all three datasets. We include it as a reference lower bound, since an approach that does not outperform it has not learned to separate malicious from benign behavior. 
%Its accuracy equals the proportion of malicious sequences in each dataset. Its F1-score is relatively high because it labels every sample as malicious. Its recall is therefore 100\%, and its precision equals the proportion of malicious sequences. 
All the experiments are run three times and reported as the average with standard deviation. 
%\hlg{Performance varies considerably across the three datasets, and this variation is largely shared by all approaches, with H201 being the most difficult dataset for every approach. The complexity of the H201 environment, where legitimate automation scripts may exhibit behavior similar to malicious activities, makes discrimination between benign and malicious sequences particularly challenging.}

MalAgent performs consistently on the MITRE and Fileless Malware datasets, whereas its performance on H201 is more sensitive to the number of examples. 
%We observed that most of MalAgent's false positives on H201 occur when the testbed's benign automation scripts run, as these scripts exhibit behavior that appears malicious. 
Increasing the number of in-context examples from 2 to 10 improves MalAgent's accuracy from 60.36\%  to 70.91\%, and reduces the false negative rate from 46.78\% to 16.79\%. However, with only 2 or 4 examples, MalAgent remains below its zero-shot H201 accuracy of 62.35\% (Table~\ref{tab:ablation}), suggesting sensitivity to the selection of in-context examples. Additionally, MalAgent's F1-score on H201 in the 2-sample and 4-sample settings (59.17\% and 63.88\%) and in the zero-shot setting (63.57\%, Table~\ref{tab:ablation}) remains below that of the majority-class baseline (69.90\%). 
 Graphite falls below the majority-class baseline on the Fileless Malware dataset in the 2-sample setting (40.79\% vs. 62.77\%), predicting the minority class for most inputs. This is expected for a supervised classifier trained on only two samples, and it highlights the deployment risk of supervised methods when labeled data is unavailable. Overall, the results show that MalAgent outperforms Graphite and SecureBERT in nearly all few-shot settings.
%, demonstrating that MalAgent can achieve competitive performance at deployment time with very few labeled samples. 
Compared with Yang \& Hsu, MalAgent achieves higher accuracy in all settings on Fileless Malware and on H201 with 6 or more samples. On MITRE, the approach of Yang \& Hsu achieves slightly higher accuracy with 8 and 10 samples (92.23\% vs. 90.70\%).
%, because many benign MITRE sequences exhibit attack-like behaviour that MalAgent tends to flag as malicious.
Nevertheless, MalAgent achieves higher recall and more accurate technique attribution on MITRE, highlighting a trade-off between detection sensitivity and false alarms.

\begin{table*}[!t]
\centering
\small
\setlength{\tabcolsep}{3pt}
\resizebox{\textwidth}{!}{%
\begin{tabular}{cl ccc ccc ccc}
\toprule
\multirow{2}{*}{\textbf{Samples}} & \multirow{2}{*}{\textbf{Method}} & \multicolumn{3}{c}{\textbf{Fileless Malware}} & \multicolumn{3}{c}{\textbf{MITRE}} & \multicolumn{3}{c}{\textbf{H201}} \\
\cmidrule(lr){3-5}\cmidrule(lr){6-8}\cmidrule(lr){9-11}
 & & FNR $\downarrow$ & Tech. $\uparrow$ & Tactic $\uparrow$ & FNR $\downarrow$ & Tech. $\uparrow$ & Tactic $\uparrow$ & FNR $\downarrow$ & Tech. $\uparrow$ & Tactic $\uparrow$ \\
\midrule
\multirow{2}{*}{2}  & Yang \& Hsu & 11.78$\pm$11.60 & 19.89$\pm$1.52 & 49.65$\pm$2.49 & 3.84$\pm$0.35 & 32.41$\pm$0.55 & 51.43$\pm$2.19 & \textbf{6.45$\pm$8.48} & - & - \\
                    & MalAgent    & \textbf{1.48$\pm$0.43} & \textbf{60.55$\pm$1.81} & \textbf{73.24$\pm$1.65} & \textbf{1.03$\pm$0.16} & \textbf{66.18$\pm$0.73} & \textbf{72.91$\pm$0.69} & 46.78$\pm$1.93 & - & - \\
\midrule
\multirow{2}{*}{6}  & Yang \& Hsu & 20.10$\pm$9.07 & 24.13$\pm$4.58 & 52.81$\pm$17.50 & 9.03$\pm$2.32 & 35.00$\pm$1.95 & 50.00$\pm$8.80 & 33.81$\pm$3.71 & - & - \\
                    & MalAgent    & \textbf{0.62$\pm$0.27} & \textbf{60.66$\pm$1.78} & \textbf{74.32$\pm$1.64} & \textbf{1.22$\pm$0.17} & \textbf{66.01$\pm$0.75} & \textbf{72.98$\pm$0.70} & \textbf{25.04$\pm$1.66} & - & - \\
\midrule
\multirow{2}{*}{10} & Yang \& Hsu & 14.61$\pm$6.36 & 28.96$\pm$4.48 & 58.22$\pm$17.91 & 8.49$\pm$1.73 & 31.10$\pm$9.60 & 59.59$\pm$1.52 & 34.63$\pm$6.78 & -& - \\
                    & MalAgent    & \textbf{0.49$\pm$0.25} & \textbf{60.60$\pm$1.85} & \textbf{73.60$\pm$1.67} & \textbf{0.93$\pm$0.15} & \textbf{63.20$\pm$0.75} & \textbf{71.92$\pm$0.69} & \textbf{16.79$\pm$1.44} & - & -\\
\bottomrule
\end{tabular}}
\caption[False negative rate, technique accuracy, and tactic accuracy of MalAgent and Yang \& Hsu.]{False negative rate (FNR), technique accuracy, and tactic accuracy of MalAgent and Yang \& Hsu~\cite{yang2026llm} (all values in \%, mean $\pm$ std).}
\label{tab:fnr_attribution}
\end{table*}

Since missed attacks are particularly critical in malware detection, Table~\ref{tab:fnr_attribution} also reports the false negative rate (FNR) and attribution accuracy. Across the reported few-shot settings, MalAgent misses at most 1.48\% of malicious sequences on Fileless Malware and MITRE, while the approach of Yang \& Hsu misses up to 20.10\% and 9.03\%, respectively, showing that its higher accuracy on MITRE comes at the cost of missing more attacks. MalAgent also identifies the correct technique better (e.g., 60.60\% vs. 28.96\% on Fileless Malware with 10 samples).

%We note that a comparison against fully-trained supervised models is outside the scope of this evaluation: MalAgent targets the deployment scenario where no labeled training data is available, so evaluating against a model trained on the full dataset would test a fundamentally different condition that does not apply to MalAgent. 

\subsection{Ablation Study \label{ab}}
% requires \usepackage{booktabs,multirow,graphicx}
\begin{table*}[t]
\centering
\setlength{\tabcolsep}{4pt}
\resizebox{\textwidth}{!}{%
\begin{tabular}{lcccccccc}
\toprule
\multirow{2}{*}{\textbf{Configuration}} & \multicolumn{4}{c}{\textbf{Detection}} & \multicolumn{2}{c}{\textbf{Attribution}} & \multicolumn{2}{c}{\textbf{Cost / sample}} \\
\cmidrule(lr){2-5}\cmidrule(lr){6-7}\cmidrule(lr){8-9}
 & Acc. & Prec. & Rec. & F1 & Technique & Tactic & Tokens & Time (s) \\
\midrule
\multicolumn{9}{c}{\textit{Fileless Malware Dataset}} \\
\midrule
MalAgent           & \textbf{91.10$\pm$0.83} & 88.85$\pm$1.08 & 98.65$\pm$0.41 & \textbf{93.50$\pm$0.64} & \textbf{60.55$\pm$1.76} & \textbf{73.33$\pm$1.65} & 7.35k & 3.64 \\
w/o ThreatProfiler & 89.35$\pm$0.86 & 85.89$\pm$1.11 & \textbf{99.87$\pm$0.01} & 92.41$\pm$0.64 & 22.36$\pm$1.53 & 46.61$\pm$1.85 & 5.82k & 3.48 \\
w/o VerdictGuard   & 90.10$\pm$0.80 & 87.85$\pm$1.05 & 98.65$\pm$0.40 & 92.94$\pm$0.45 & 59.73$\pm$1.89 & 73.22$\pm$1.69 & 5.54k & 3.15 \\
w/o RAG            & 89.98$\pm$0.85 & 86.94$\pm$1.09 & 99.51$\pm$0.24 & 92.80$\pm$0.64 & 18.21$\pm$1.40 & 41.58$\pm$1.76 & 5.57k & 3.95 \\
w/o ThreatProfiler \& VerdictGuard & 81.33$\pm$1.12 & \textbf{92.78$\pm$0.99} & 77.25$\pm$1.47 & 84.25$\pm$1.02 & 38.02$\pm$2.02 & 41.40$\pm$2.01 & 4.00k & 2.99 \\
\midrule
\multicolumn{9}{c}{\textit{MITRE Dataset}} \\
\midrule
MalAgent           & 89.22$\pm$0.37 & 85.30$\pm$0.50 & 99.00$\pm$0.15 & 91.64$\pm$0.30 & \textbf{66.24$\pm$0.75} & \textbf{77.07$\pm$0.71} & 6.57k & 5.05 \\
w/o ThreatProfiler & 84.78$\pm$0.44 & 79.91$\pm$0.58 & \textbf{99.51$\pm$0.10} & 88.64$\pm$0.36 & 51.27$\pm$0.79 & 63.64$\pm$0.68 & 5.33k & 4.95 \\
w/o VerdictGuard   & 89.08$\pm$0.38 & 85.18$\pm$0.53 & 98.90$\pm$0.16 & 91.53$\pm$0.32 & 66.09$\pm$0.76 & 77.04$\pm$0.70 & 5.23k & 4.68 \\
w/o RAG            & 88.83$\pm$0.38 & 84.76$\pm$0.52 & 99.10$\pm$0.15 & 91.37$\pm$0.31 & 50.86$\pm$0.67 & 66.86$\pm$0.69 & 4.51k & 3.05 \\
w/o ThreatProfiler \& VerdictGuard & \textbf{92.25$\pm$0.32} & \textbf{94.81$\pm$0.35} & 92.05$\pm$0.42 & \textbf{93.40$\pm$0.28} & 50.25$\pm$0.81 & 60.97$\pm$0.75 & 3.98k & 4.59 \\
\midrule
\multicolumn{9}{c}{\textit{H201 Dataset}} \\
\midrule
MalAgent           & \textbf{62.35$\pm$1.40} & 66.18$\pm$1.91 & \textbf{61.16$\pm$1.87} & \textbf{63.57$\pm$1.56} & -- & -- & 11.99k & 5.97 \\
w/o ThreatProfiler & 54.52$\pm$1.43 & 58.21$\pm$2.01 & 54.32$\pm$1.95 & 56.20$\pm$1.69 & -- & -- & 9.04k & 5.49 \\
w/o VerdictGuard   & 54.90$\pm$1.37 & 57.53$\pm$1.92 & 61.02$\pm$1.84 & 59.22$\pm$1.60 & -- & -- & 8.74k & 5.08 \\
w/o RAG            & 56.91$\pm$1.40 & 60.92$\pm$1.97 & 55.21$\pm$1.92 & 57.92$\pm$1.66 & -- & -- & 9.99k & 5.07 \\
w/o ThreatProfiler \& VerdictGuard & 58.98$\pm$1.37 & \textbf{67.14$\pm$2.20} & 46.40$\pm$1.99 & 54.88$\pm$1.83 & -- & -- & 5.79k & 4.61 \\
\bottomrule
\end{tabular}}
\caption[Ablation study of MalAgent]{Ablation study of MalAgent (metrics in \%, mean $\pm$ std).}
\label{tab:ablation}
\end{table*}

We assess the contribution of each agent, namely ThreatProfiler, ThreatClassifier, VerdictGuard,  and the RAG retrieval module within ThreatClassifier, by disabling each one of them in turn and re-running the pipeline on all three datasets in a zero-shot setting, with results averaged across three runs. Since FeedbackIntegrator learns from the cases escalated by  VerdictGuard (%
%see Figure~\ref{}),
see Figure~\ref{fig:flow}), and this learning influences subsequent predictions, removing any component may also alter the feedback it receives. For instance, without the VerdictGuard agent, no case is escalated, so the effect of removing  VerdictGuard could not be distinguished from that of disabling  FeedbackIntegrator. Therefore, to isolate the contribution of each component and ensure a fair comparison across configurations, FeedbackIntegrator is disabled in all ablation configurations. Its contribution is evaluated separately in Section~\ref{human_review}. 
When ThreatProfiler is disabled, ThreatClassifier generates a verdict directly based on the process event sequence. When VerdictGuard is disabled, ThreatClassifier's verdict is final for every sequence. Finally,  when the RAG retrieval module within ThreatClassifier is disabled, ThreatClassifier selects techniques based only on the underlying LLM knowledge, without relying on retrieved candidates. 

Table~\ref{tab:ablation} presents the results. Since MalAgent generates a MITRE technique and tactic attribution alongside every malicious verdict, the ablation also measures the contribution of each component to technique and tactic identification. The Technique and Tactic columns report the percentage of correctly predicted MITRE ATT\&CK technique IDs and tactics. The Tokens and Time columns report the average total number of tokens (input and output) and the average processing time per sample, respectively. The Detection column reports the accuracy, precision, recall, and F1-score of the binary classification, with \textsc{Malicious} as the positive class. All detection and attribution metrics are reported as mean $\pm$ standard deviation over three runs. Technique and tactic accuracy are not reported for H201, for which no technique-level ground truth is available.

The full pipeline achieves the highest accuracy on the Fileless Malware and H201 datasets, indicating that each component contributes to detection accuracy. ThreatProfiler provides the largest gain on the H201 dataset, where removing it reduces accuracy from 62.35\% to 54.52\%. Additionally, removing ThreatProfiler reduces precision on all datasets. This suggests 
that  summarizing process event sequences helps ThreatClassifier focus on relevant behavioral information, thereby improving classification performance.
%that process event sequences are too noisy to classify, and that directly generating a verdict on them significantly reduces model performance. 
Removing RAG has a small effect on the binary classification for the Fileless Malware and MITRE datasets, but substantially degrades technique accuracy. For example, technique accuracy decreases from 60.55\% to 18.21\% on the Fileless Malware dataset without RAG, showing that RAG improves technique mapping by grounding predictions in retrieved MITRE ATT\&CK entries. Without VerdictGuard, performance on the MITRE and Fileless Malware datasets changes only moderately. However, accuracy on H201 drops significantly, from 62.35\% to 54.90\%. Further investigation shows that VerdictGuard corrects around 7.8\% of H201 sequences through retries in the full pipeline. This observation is consistent with the 7.45-point drop in accuracy when VerdictGuard is removed.
%This explains most of the 7.45-point drop when VerdictGuard is removed.
%the hardest dataset 
%Removing both ThreatProfiler and VerdictGuard leaves only ThreatClassifier with RAG, which is equivalent to prompting a single LLM with the same retrieval. Therefore shows whether the multi-agent design is needed. Removing both agents reduces accuracy from 91.10\% to 81.33\% on Fileless Malware and from 66.03\% to 58.98\% on H201, mainly because recall drops sharply (from 98.65\% to 77.25\% and from 73.36\% to 46.40\%, respectively), showing that a single LLM misses many malicious sequences that MalAgent detects. On MITRE, removing both agents helps achieve higher accuracy, precision, and  F1-score on MITRE, but its recall drops from 99.00\% to 92.05\%, and its technique and tactic accuracy drop by 5.99 and 6.10 points. This suggests that the benefit of the multi-agent design is not higher accuracy in every case, but the ability to detect a higher proportion of malicious sequences and attribute techniques when no labeled examples are available. 
Removing both ThreatProfiler and VerdictGuard leaves only ThreatClassifier with RAG, which is equivalent to prompting a single LLM with the same retrieval mechanism. Therefore, this configuration allows us to assess the benefits of the multi-agent design. 
%Without ThreatProfiler, RAG retrieves candidate techniques using the raw process event sequence as the query, instead of the behavioral summary, which substantially reduces technique and tactic accuracy. Furthermore, without VerdictGuard, ThreatClassifier's verdict is final, so a wrong verdict can no longer be corrected through verification and retry. 
%The resulting configuration misses more malicious sequences. 
%On MITRE, the single LLM achieves higher accuracy, precision, and F1-score, while producing fewer false positives.
%because labeling fewer sequences as malicious also avoids false positives on benign sequences that resemble attack activity. 
%However, it misses more attacks and attributes techniques less accurately. The two agents also depend on each other. For example, removing VerdictGuard alone leaves performance almost unchanged on Fileless Malware and MITRE, whereas removing ThreatProfiler alone reduces precision.
%This suggests that behavioral summarization may facilitate verdict verification and that the two agents play complementary roles.%This suggests that VerdictGuard needs the behavioral summary from ThreatProfiler to verify a verdict correctly.

Compared with the single LLM, the full pipeline achieves higher recall across all three datasets, as well as higher accuracy and F1-score on Fileless Malware and H201. It also improves technique and tactic attribution on both datasets for which attribution ground truth is available. On MITRE, however, the single LLM achieves higher accuracy, precision, and F1-score while producing fewer false positives, at the cost of missing more malicious sequences and attributing techniques less accurately. 
The multi-agent pipeline thus reduces false negatives at the expense of more false positives. In malware detection, this trade-off may be preferable, as a missed malicious sequence can leave an attack undetected, whereas a false positive can be investigated and dismissed by a security analyst.
The benefit of the multi-agent architecture therefore lies in its ability to detect a larger proportion of malicious sequences and more accurately characterize their underlying attack techniques across different datasets. The ablation results further suggest that ThreatProfiler and VerdictGuard play complementary roles: removing VerdictGuard alone has a limited impact on Fileless Malware and MITRE, whereas removing ThreatProfiler alone reduces precision across all three datasets.

%\hl{We then examine whether these gains justify the additional cost. Compared with the single LLM, the full pipeline uses 1.7 to 2.1 times more tokens per sample, mostly due to VerdictGuard and ThreatProfile, while its processing time per sample increases by only 0.46 to 1.36 seconds. With this cost, MalAgent detects about 170, 280, and 180 more malicious sequences on Fileless Malware, MITRE, and H201, respectively, and improves technique accuracy by 22.53 points on Fileless Malware and 5.99 points on MITRE. On MITRE, this gain comes with about 490 more false positives that an analyst needs to dismiss. Since a missed malicious sequence leaves an attack undetected, while a false positive mainly costs analyst time, the gains in recall and attribution justify an additional cost of less than 1.5 seconds per sample. Therefore, the benefit of the multi-agent design is not higher accuracy in every case, but the ability to detect a higher proportion of malicious sequences and attribute techniques when no labeled examples are available.}

We then examine whether these gains justify the additional cost. Compared with the single LLM, the full pipeline uses about twice as many tokens per sample, mostly due to VerdictGuard and ThreatProfiler, while its processing time per sample increases by 10--30\% (0.46 to 1.36 seconds). With this additional cost, MalAgent detects more malicious sequences on all three datasets and attributes techniques more accurately. Since a missed malicious sequence leaves an attack undetected, while a false positive mainly costs analyst time, the gains in recall and attribution can justify the relative increase in cost over the single LLM. 

To estimate the resulting analyst workload, we derive the approximate number of alerts from the mean precision and recall in Table~\ref{tab:ablation}. On MITRE, the full pipeline raises about 490 more false positives than the single LLM (about 700 vs. 210 out of 6,858 sequences), while detecting about 280 more malicious sequences. On Fileless Malware and H201, it raises about 50 and 60 more false positives, while detecting about 170 and 100 more malicious sequences, respectively. Each alert comes with a justification and an ATT\&CK technique that the analyst can check against the cited events, which can help dismiss false positives quickly. Whether this workload is manageable in practice depends on the event volume and on the analyst capacity of the deployment environment.

%\hlg{Overall, the ablation shows that RAG is essential for technique attribution and that ThreatProfiler and VerdictGuard jointly improve recall and attribution compared with the single LLM, while their effect on accuracy depends on the dataset. Therefore, the benefit of the multi-agent design is not higher accuracy in every case, but the ability to detect a higher proportion of malicious sequences and attribute techniques when no labeled examples are available.}

%\hl{Regarding computational cost, the full pipeline uses 1.7 to 2.1 times more tokens per sample than the single LLM with RAG (e.g., 7.35k vs. 4.00k tokens on Fileless Malware), while its processing time per sample increases by only 0.46 to 1.36 seconds (10--30\%). VerdictGuard is the most expensive agent, adding 1.34k to 3.25k tokens and 0.37 to 0.89 seconds per sample, followed by ThreatProfiler, which adds 1.24k to 2.95k tokens and 0.10 to 0.48 seconds per sample. Both agents cost the most on H201, where MalAgent also uses the most tokens per sample. Compared with the gains in recall on Fileless Malware and H201 and in technique attribution on all datasets, this additional cost is moderate.} 

\subsection{Human Review Update with FeedbackIntegrator \label{human_review}}
\begin{table*}[t]
\centering
\small
\setlength{\tabcolsep}{4pt}
\begin{tabular}{cccccccc}
\toprule
\multicolumn{2}{c}{\textbf{Feedback}} & \multicolumn{5}{c}{\textbf{Detection}} & \multirow{2}{*}{\textbf{\begin{tabular}{@{}c@{}}Review\\Rate\end{tabular}}} \\
\cmidrule(lr){1-2}\cmidrule(lr){3-7}
\begin{tabular}{@{}c@{}}RAG\\upd.\end{tabular} & \begin{tabular}{@{}c@{}}Constr.\\upd.\end{tabular} & Acc. & \begin{tabular}{@{}c@{}}Acc.\\w/o corr.\end{tabular} & Prec. & Rec. & F1 & \\
\midrule
\multicolumn{8}{c}{\textit{Fileless Malware Dataset}} \\
\midrule
\checkmark & \checkmark & \textbf{94.04$\pm$0.67} & \textbf{93.88$\pm$0.68} & \textbf{92.54$\pm$0.88} & 98.77$\pm$0.38 & \textbf{95.55$\pm$0.50} & 1.27$\pm$0.05 \\
\checkmark & --         & 93.32$\pm$0.71 & 93.24$\pm$0.69 & 91.50$\pm$0.93 & \textbf{98.90$\pm$0.36} & 95.05$\pm$0.55 & 2.07$\pm$0.38 \\
\midrule
\multicolumn{8}{c}{\textit{MITRE Dataset}} \\
\midrule
\checkmark & \checkmark & \textbf{91.79$\pm$0.32} & \textbf{91.63$\pm$0.33} & \textbf{88.64$\pm$0.47} & 98.92$\pm$0.16 & \textbf{93.50$\pm$0.27} & 1.14$\pm$0.04 \\
\checkmark & --         & 90.80$\pm$0.36 & 90.62$\pm$0.34 & 87.37$\pm$0.50 & 98.88$\pm$0.16 & 92.77$\pm$0.29 & 1.53$\pm$0.03 \\
\midrule
\multicolumn{8}{c}{\textit{H201 Dataset}} \\
\midrule
\checkmark & \checkmark & \textbf{72.82$\pm$1.43} & \textbf{72.18$\pm$1.23} & \textbf{71.73$\pm$1.99} & 81.55$\pm$1.95 & \textbf{76.32$\pm$1.64} & 1.50$\pm$0.18 \\
\checkmark & --         & 70.34$\pm$1.32 & 69.57$\pm$1.32 & 68.74$\pm$1.89 & \textbf{82.14$\pm$1.84} & 74.85$\pm$1.52 & 1.80$\pm$0.26 \\
\bottomrule
\end{tabular}
\caption{Contribution of the two FeedbackIntegrator mechanisms (all values in \%, mean $\pm$ std). \textit{RAG upd.}: reviewed cases added to the vector database; \textit{Constr. upd.}: revision of the behavioral constraints; \textit{Acc. w/o corr.}: accuracy without human correction; \textit{Review Rate}: percentage of sequences escalated to human review.}
\label{tab:exp2}
\end{table*}
%We then evaluate MalAgent with the FeedbackIntegrator agent enabled. 
%To demonstrate MalAgent's performance without any labeled training data, we deploy it in the zero-shot setting, i.e., without any in-context examples. Ground-truth labels are available for the datasets used in this experiment, so for human review, we directly feed FeedbackIntegrator the ground-truth annotations from the dataset. Because an escalated sequence takes the analyst label as MalAgent's output, it is counted as correct in Table~\ref{tab:exp2}; with review rates of 1.14--1.50\%, this contributes at most 1.5 points of accuracy, and the remaining gain reflects the vector database and constraints updated from these analyst labels.
We deploy MalAgent in the zero-shot setting, i.e., without any in-context examples and without labeled training data. The only labels MalAgent receives are those of the sequences escalated for human review. Since ground-truth labels are available for the datasets used in this experiment, we simulate the security analyst by feeding FeedbackIntegrator the ground-truth annotation of each escalated sequence. This assumes error-free analyst feedback, whereas in real deployments analysts may occasionally mislabel a sequence. Evaluating FeedbackIntegrator under such imperfect feedback is left to future work (see Section~\ref{conclusion}). The sequences of each dataset are processed in temporal order, and the vector database, the behavioral constraints, and the malicious \texttt{ProcessGuid} list are reset between runs. Each sequence is classified before its label becomes available to MalAgent, so the feedback obtained from a reviewed sequence affects only the predictions for subsequent sequences.

\begin{figure}[!htbp]
    \centering
    \includegraphics[width=1\linewidth]{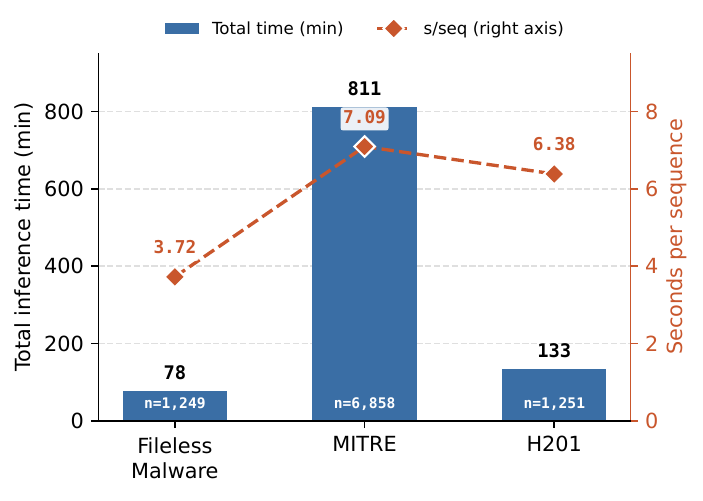}
    \caption{End-to-end inference time and per-sequence processing rate of MalAgent across three datasets.}
    \label{fig:inference}
\end{figure}

When FeedbackIntegrator is enabled, two actions are performed. First, the reviewed case is added to the vector database. Then, FeedbackIntegrator updates the behavioral constraints. To assess the contribution of each action, we run the experiment in two configurations: (1) RAG update, with the behavioral constraint update disabled, and (2) both RAG update and behavioral constraint update enabled. The results across all datasets are presented in Table~\ref{tab:exp2}. Compared with the configuration in which both actions are disabled and no sequence is reviewed (MalAgent in Table~\ref{tab:ablation}), the F1-score improves substantially, by 12.75 points, on the H201 dataset. The Review Rate column in Table~\ref{tab:exp2} shows the fraction of sequences escalated to human review: with both actions enabled, $1.27\%$, $1.14\%$, and $1.50\%$ of sequences are escalated on Fileless Malware, MITRE, and H201, respectively, indicating that performance gains are achieved by reviewing only a small number of sequences. Since an escalated sequence takes the analyst's label as MalAgent's final output, every escalated sequence is counted as correct when computing the accuracy in Table~\ref{tab:exp2}. To separate the effect of the feedback mechanism from that of the human correction itself, we also report the accuracy without human correction (Acc. w/o corr.), in which each escalated sequence keeps the prediction MalAgent made before the review. The two columns differ by at most 0.77 points (on H201), so almost all of the improvement comes from the feedback mechanism. With both actions enabled and without human correction, accuracy still improves over the configuration without feedback by 2.78, 2.41, and 9.83 points on Fileless Malware, MITRE, and H201, respectively.
%A sequence is escalated in two cases: when VerdictGuard accepts its prediction with low confidence, or when it is still rejected after $k=2$ retry rounds. As discussed in Section~\ref{cf}, the second case is rare, so the review rates in Table~\ref{tab:exp2} mainly come from low-confidence acceptances. 
In general, the RAG update action improves performance, raising F1 by 1.55, 1.13, and 11.28 points on Fileless Malware, MITRE, and H201, respectively. Adding the constraint update brings a further small improvement (up to 1.47 F1 points on H201) and reduces the review rate on all datasets, suggesting that behavioral constraint updates help ThreatClassifier reach the correct verdict without escalation. These results indicate that FeedbackIntegrator can efficiently learn from human-reviewed cases and continuously improve its performance. Regarding computational cost, Figure~\ref{fig:inference} reports the average end-to-end inference time per dataset and per sequence, including FeedbackIntegrator, which is disabled in Table~\ref{tab:ablation}. MalAgent processes sequences at 3.7--7.1\,s/seq on two A100 80\,GB GPUs, completing a full dataset run in 78--811\,min depending on dataset size and complexity.

\subsection{Detection of Unseen Malware Families \label{unseen_family}}

To assess whether MalAgent can detect and adapt to unseen malware families, we split the Fileless Malware dataset into four subsets (remcos, brute\_ratel, winpeas, and winter-vivern), each containing the corresponding family's malicious sequences together with the benign sequences captured alongside it. The families are presented to MalAgent one at a time. The reviewed cases are stored in the vector database, and the behavioral constraints updated by FeedbackIntegrator are carried over from one family to the next. Therefore, when a family arrives, it is unseen by MalAgent's vector database and behavioral constraints. Performance is computed separately for each family. To account for the effect of the arrival order, we repeat the experiment with five different random family orders.  The mean and standard deviation across the five runs are reported in Table \ref{tab:unseen}. 
%, whereas we report detailed results of all runs in Appendix \ref{unseen_appendix}.
We observe that the arrival order has a limited effect on the overall performance of MalAgent. Across the five runs, recall remains stable, whereas precision varies depending on the position of each family.
In general, the results show that MalAgent detects most malicious sequences of an unseen malware family. The recall score remains above 90\% on average across families, suggesting that MalAgent effectively detects malicious sequences it has not encountered before. However, for brute\_ratel and winter-vivern, precision scores are lower and show high variance, indicating that MalAgent mistakes many benign activities for malicious ones. In practice, this could be mitigated by providing MalAgent with knowledge of the environment's normal activity. For example, an administrator can add representative examples of routine administrative behavior to the vector database. 
The results for winter-vivern should also be interpreted cautiously given the limited number of samples. Overall, the results indicate that, with analyst feedback, MalAgent keeps a high recall when processing previously  unseen malware families.
%, %
%while its precision on some families remains low.
%even though these families are not represented in its vector database or behavioral constraints when they first arrive.
\begin{table}[t]
\centering
\setlength{\tabcolsep}{3pt}
\resizebox{\columnwidth}{!}{%
\begin{tabular}{lccccc}
\toprule
\textbf{Family} & \textbf{n} & \textbf{Accuracy} & \textbf{Precision} & \textbf{Recall} & \textbf{F1} \\
\midrule
remcos        & 616 & 92.11$\pm$1.35 & 88.39$\pm$1.79 & 100.00$\pm$0.00 & 93.83$\pm$1.00 \\
brute\_ratel  & 152 & 87.76$\pm$3.07 & 56.61$\pm$7.40 & 90.43$\pm$1.94 & 69.43$\pm$5.70 \\
winpeas       & 451 & 89.45$\pm$1.73 & 96.61$\pm$0.74 & 91.61$\pm$1.72 & 94.04$\pm$1.02 \\
winter-vivern & 30  & 88.67$\pm$6.06 & 65.96$\pm$13.86 & 100.00$\pm$0.00 & 78.84$\pm$9.74 \\
\midrule
\textbf{All}  & 1,249 & \textbf{90.54$\pm$1.06} & \textbf{90.44$\pm$1.09} & \textbf{95.47$\pm$0.89} & \textbf{92.88$\pm$0.78} \\
\bottomrule
\end{tabular}%
}
\caption{MalAgent on unseen malware families (Fileless Malware dataset): mean $\pm$ standard deviation over five random family orders.}
\label{tab:unseen}
\end{table}

\subsection{Summarization and Justification Quality \label{quality_analysis}}

\hl{Finally, we assess the quality of MalAgent's outputs, including ThreatProfiler's behavioral summaries \mbox{$S$} and ThreatClassifier's verdict justifications \mbox{$j$}. We use RAGAS~\mbox{\cite{es2024ragas}}, a widely used open-source framework that evaluates LLM outputs with an LLM judge. RAGAS is reference-free, i.e., it does not need human-written reference summaries or justifications, which are not available for our datasets. We use GPT-4o as the judge model. GPT-4o is different from MalAgent's backbone LLM, so the judge does not evaluate its own outputs.}

%\hl{To evaluate the summaries, we use the Faithfulness metric defined in RAGAS~\mbox{\cite{es2024ragas}}. Faithfulness measures how factually consistent a summary is with the process event sequence \mbox{$\mathcal{E}_g$} it summarizes. The judge first splits the summary \mbox{$S$} into a set of atomic claims \footnote{An atomic claim is the smallest statement that can be checked as true or false on its own.}0 \mbox{$C$}. It then checks each claim against \mbox{$\mathcal{E}_g$}, where $V$ is the total number of claims supported according to \mbox{$\mathcal{E}_g$}. Faithfulness is defined as}
%\begin{equation}
%\mathrm{Faithfulness}(S, \mathcal{E}_g) = \frac{|V|}{|C|} \label{eq:faithfulness}
%\end{equation}
\hl{To evaluate the summaries, we use the Faithfulness metric defined in RAGAS~\mbox{\cite{es2024ragas}}, which measures how factually consistent a summary is with the process event sequence \mbox{$\mathcal{E}_g$} it summarizes. The judge first splits the summary \mbox{$S$} into a set of atomic claims\footnote{An atomic claim is the smallest statement that can be checked as true or false on its own.} \mbox{$P$}. It then checks each claim against \mbox{$\mathcal{E}_g$}. A claim is supported if the judge decides that it can be directly inferred from \mbox{$\mathcal{E}_g$}. Let \mbox{$P_s \subseteq P$} be the set of claims supported by \mbox{$\mathcal{E}_g$}. Faithfulness is defined as:}
\begin{equation}
\mathrm{Faithfulness}(S, \mathcal{E}_g) = \frac{|P_s|}{|P|} \label{eq:faithfulness}
\end{equation}
The score ranges from 0 to 1, where  a score of 1 means that every claim in the summary is supported by the raw logs, so it does not  contain hallucinated events. For example, a summary of a simple nslookup log may state \textit{``the user runs nslookup to resolve the IP address xxx.xxx.xxx''}. If both the command and the IP address appear in the log, this summary gets a score of 1.
However, Faithfulness is not suitable for the justification. A justification does not only restate the events. It also interprets them, by explaining the intent behind the behavior and linking it to an ATT\&CK technique. These interpretive claims are inferences, so they do not appear in the raw logs, and Faithfulness counts them as unsupported. 
%\hlg{For example, consider a sequence in which a process runs nslookup on many consecutive IP addresses of the same subnet within a short time. A correct justification is \textit{``The process event sequence shows many nslookup invocations targeting consecutive IP addresses within a single subnet in a short time window. Legitimate DNS lookups typically target a small number of known hostnames rather than iterating over an address range. This pattern indicates network reconnaissance to enumerate active hosts on the subnet''}. The reasoning is valid, but claims such as \textit{"network reconnaissance"} or \textit{"enumerate active hosts"} cannot be found in the sequence. Therefore, this justification gets a low Faithfulness score.} 

We therefore evaluate justifications with Aspect Critique\footnote{\url{https://docs.ragas.io/en/stable/concepts/metrics/available_metrics/aspect_critic/}}. 
%Aspect Critique is a binary evaluation metric that assesses generated text quality against specific predefined aspects.
In Aspect Critique, the judge LLM checks whether an output satisfies a criterion written in natural language, called the aspect, and returns a binary verdict. For justifications, we define the following criterion. Given the behavioral summary \mbox{$S$}, the technique description \mbox{$t$}, and the justification \mbox{$j$}, the criterion is \textit{``Assign 1 if the reasoning logically follows from the evidence and technique description, with all interpretive claims reasonably supported by the specific facts cited, and 0 if the response reaches a conclusion not adequately backed by the evidence, cites irrelevant details, or makes a reasoning beyond what the evidence supports''}.
Let \mbox{$\mathcal{J}$} be the set of justifications generated on a dataset. For each \mbox{$j \in \mathcal{J}$}, the judge returns a binary score \mbox{$a(j) \in \{0,1\}$}, where \mbox{$a(j)=1$} if \mbox{$j$} satisfies the criterion above. We compute the Aspect Critique score of a dataset as the fraction of justifications that satisfy the criterion:
\begin{equation}
\mathrm{AspectCritique}(\mathcal{J}) = \frac{1}{|\mathcal{J}|}\sum_{j \in \mathcal{J}} a(j) \label{eq:aspect}
\end{equation}
\hl{For example, a score of 0.90 means that the judge accepts 90\% of the justifications as logically supported by the summary and the technique description.}

For the full pipeline run with FeedbackIntegrator enabled (see Section~\ref{human_review}), we collect all behavioral summaries $S$ and justifications $j$ for each dataset. We then compute the Faithfulness score for each summary and Aspect Critique score for each justification, and average those scores per dataset. The results are presented in Table~\ref{tab:quality}. %The behavioral summaries achieve Faithfulness scores between 0.77 and 0.80 across the three datasets, indicating that the large majority of summary claims are directly verifiable against the raw logs. The justifications achieve Aspect Critique scores from 0.82 to 0.90, indicating that, according to the LLM judge, MalAgent's justifications draw conclusions that logically follow from the behavioral summary and the technique description.
\hl{The behavioral summaries achieve Faithfulness scores between 0.77 and 0.80 across the three datasets, indicating that the large majority of summary claims are directly verifiable against the raw logs.}
\hl{The Aspect Critique scores range from 0.82 to 0.90, indicating that the majority of justifications provide reasoning that is logically supported by the behavioral summary and the selected technique description.
%The judge assesses each justification against the behavioral summary and the description of the technique selected by ThreatClassifier. When the selected technique is correct, its description matches the observed behavior, so the judge is more likely to assign 1. 
MITRE achieves the highest score, which may partly be explained by the higher technique attribution accuracy observed on this dataset compared with Fileless Malware (see Table~\mbox{\ref{tab:ablation}}). Despite the greater difficulty of malware detection on H201, MalAgent maintains comparable summary and justification quality. }

\begin{table}[t]
\centering
\resizebox{\columnwidth}{!}{%
\begin{tabular}{lcc}
\toprule
\textbf{Dataset} & \textbf{Faithfulness (Summary)} & \textbf{Aspect Critique (Justification)} \\
\midrule
Fileless Malware & 0.7735 & 0.8211 \\
MITRE   & 0.7807 & 0.9032 \\
H201    & 0.8002 & 0.8465 \\
\bottomrule
\end{tabular}%
}
\caption{Average Faithfulness of the behavioral summaries and Aspect Critique score of the justifications.}
\label{tab:quality}
\end{table}

\section{Conclusion \label{conclusion}}

In this paper, we proposed MalAgent, an agentic framework for detecting fileless malware that does not require labeled training samples at deployment. By leveraging LLM reasoning with Retrieval-Augmented Generation, MalAgent achieves strong performance in identifying fileless malware through Windows behavioral analysis. The multi-agent architecture, including ThreatProfiler, ThreatClassifier, and VerdictGuard, operates collaboratively like a real analyst team, while FeedbackIntegrator continuously updates and modifies the agents' behavioral constraints to enhance performance. 
%Experimental results show that MalAgent achieves competitive performance at deployment time without task-specific training, and that FeedbackIntegrator further improves it at inference time, raising the F1-score on H201 from 63.57\% to 76.32\% while escalating only 1.5\% of sequences for analyst review. However, the main limitation of MalAgent is inference time, which currently restricts its applicability in real-time detection environments.  In future work, we aim to explore optimization strategies to reduce inference latency.
Experimental results show that MalAgent achieves competitive performance at deployment time without task-specific training, and that FeedbackIntegrator further improves it at inference time, raising the F1-score from 93.50\% to 95.55\% on Fileless Malware, from 91.64\% to 93.50\% on MITRE, and from 63.57\% to 76.32\% on H201, while escalating at most 1.5\% of sequences for analyst review. The main limitation of MalAgent is its inference cost. It currently processes a sequence in 3.7--7.1\,s on two A100 GPUs, which may limit its throughput on hosts that generate large volumes of events. In future work, we aim to reduce inference latency through optimization strategies such as model quantization, parallel processing of process event sequences, and lighter backbone LLMs. We also plan to evaluate FeedbackIntegrator in more realistic settings, in which analyst feedback may contain labeling errors. Finally, future work will investigate the adversarial robustness of MalAgent, for example against indirect prompt injection through attacker-controlled fields of the event logs (e.g., command lines or file names) and against poisoning of the vector database, and develop appropriate countermeasures. 
%We believe MalAgent represents a meaningful step toward intelligent, training-free malware detection and lays a foundation for the next generation of LLM-driven cybersecurity frameworks.

% CRediT, competing interests, funding, data availability,
% GenAI declaration, acknowledgements (placed before the appendix,
% matching the published C&S article layout)

\section*{CRediT authorship contribution statement}

\textbf{Nguyen Khanh Son:} Conceptualization, Methodology, Software, Investigation, Formal analysis, Visualization, Writing -- original draft.
\textbf{Barbara Carminati:} Conceptualization, Formal analysis, Supervision, Validation, Writing -- review \& editing.
\textbf{Elena Ferrari:} Conceptualization, Formal analysis, Supervision, Validation, Writing -- review \& editing.

\section*{Declaration of competing interest}
The authors declare that they have no known competing financial interests or personal relationships that could have appeared to influence the work reported in this paper.

\section*{Funding}

This research did not receive any specific grant from funding agencies in the public, commercial, or not-for-profit sectors.

\section*{Data availability}
The source code of MalAgent and the processed datasets are available at \url{https://github.com/sonnk1108/MalAgent1108}. The raw Sysmon logs are publicly available from the Splunk Attack Data Repository~\cite{splunk} and the DARPA OpTC dataset~\cite{optc,majorczyk2025new}.

% Appendix A (agent prompts) moved to the separate supplementary file
% supplementary.tex (not counted in the 12,000-word limit). To restore,
% uncomment the block below.
%\appendix
%% Elsevier style: appendix headings read "Appendix A. Title" (subsections stay A.1, A.2, ...)
%\makeatletter
%\let\cas@origseccntformat\@seccntformat
%\renewcommand\@seccntformat[1]{%
%  \ifstrequal{#1}{section}{Appendix~\csname thesection\endcsname.\hskip 0.5em}{\cas@origseccntformat{#1}}}
%\makeatother
%\input{Sections/appendix}

% elsarticle-num: Elsevier's official numbered style. Unlike cas-model2-names,
% it handles web entries that have no author/year without printing ", ."
\bibliographystyle{elsarticle-num}
\bibliography{ref}

%% Vitae (requested by C&S): <=100 words per author + passport photo,
%% also uploaded as a separate editable file at submission.
%\bio{Figures/author1.jpg}
%Author One is a PhD student ...
%\endbio

\end{document}